\documentclass[hidelinks,onefignum,onetabnum]{siamart251216}

\usepackage{lipsum}
\usepackage{amsfonts}
\usepackage{graphicx}
\usepackage{array}
\usepackage{makecell}
\usepackage{epstopdf}
\usepackage{algorithmic}
\usepackage{amssymb}
\ifpdf
  \DeclareGraphicsExtensions{.eps,.pdf,.png,.jpg}
\else
  \DeclareGraphicsExtensions{.eps}
\fi

\usepackage{adjustbox}

\newcolumntype{C}[1]{>{\centering\arraybackslash}m{#1}}

\newcommand{\diagfig}[1]{%
  \adjustbox{valign=m,margin=0pt 2pt 0pt 2pt}{%
    \includegraphics[width=2cm]{#1}%
  }%
}

\newcommand{\tcell}[1]{%
  \adjustbox{valign=m,margin=0pt 0pt 0pt 15pt}{#1}%
}

\newcommand{\mcell}[1]{%
  \adjustbox{valign=m,margin=0pt 0pt 0pt 15pt}{$#1$}%
}

\newcommand{\mmcell}[1]{%
  \adjustbox{valign=m,margin=0pt 0pt 0pt 4.5pt}{$\begin{array}{c}#1\end{array}$}%
}

\newsiamremark{remark}{Remark}
\newsiamremark{hypothesis}{Hypothesis}
\crefname{hypothesis}{Hypothesis}{Hypotheses}
\newsiamthm{claim}{Claim}
\newsiamremark{fact}{Fact}
\crefname{fact}{Fact}{Facts}
\newtheorem{assumption}{Assumption}
\crefname{assumption}{Assumption}{Assumptions}

\headers{Moving-Interface ODE model: Modeling Spatio-Temporal Heterogeneity in Infectious Disease Transmission}{Yi Lu, Yanni Xiao, Zhen Jin, and Biao Tang}

\title{Moving-Interface ODE model: Modeling Spatio-Temporal Heterogeneity in Infectious Disease Transmission\thanks{\funding{This research was supported by the National Natural Science Foundation of China (grants 12522124, 12371502) and the Major International (Regional) Joint ResearchProject of the National Natural Science Foundation of China (12220101001).}}}

\author{Yi Lu\thanks{Biao Tang is the corresponding author. School of Mathematics and Statistics, Xi'an Jiaotong University, Xi'an, 710049, People's Republic of China 
  (\email{luyix@stu.xjtu.edu.cn}, \email{yxiao@mail.xjtu.edu.cn}), (\email{biaotang@xjtu.edu.cn}).}
\and Yanni Xiao\footnotemark[2]
\and Zhen Jin\thanks{Complex Systems Research Center, Shanxi University, Taiyuan, 030006, People's Republic of China (\email{jinzhn@263.net}).}
\and Biao Tang\footnotemark[4]
}

\usepackage{amsopn}

\ifpdf
\hypersetup{
  pdftitle={Moving-Interface ODE model: Modeling Spatio-Temporal Heterogeneity in Infectious Disease Transmission},
  pdfauthor={Yi Lu, Yanni Xiao, Zhen Jin, and Biao Tang}
}
\fi

\begin{document}

\maketitle
\markboth{MOVING-INTERFACE ODE MODEL}{YI LU, YANNI XIAO, ZHEN JIN, AND BIAO TANG} 

\begin{abstract}
Spatially heterogeneous models can capture complex transmission patterns but often pose substantial challenges for theoretical analysis and data integration, whereas purely homogeneous models may suffer from reduced accuracy. To address this limitation, we introduce the concept of a moving-interface ODE model, inspired by the boundary-evolution idea of free-boundary PDE models. In this framework, a finite-dimensional homogeneous ODE system is formulated over a dynamically evolving transmission domain bounded by a moving interface. Taking infectious disease transmission as a representative example, we propose a general compartmental model with a general moving interface, where the interface evolution law encompasses three classical types of free-boundary conditions in PDE models.
Using the classical SIR model with a general moving interface as a case study, we show that, in the absence of demographic dynamics, spatio-temporal heterogeneity of susceptibles can reduce both the final epidemic size and the herd immunity threshold. A specific interface evolution law recovers our previously developed model, which has been shown to fit epidemic time-series data effectively and improve prediction accuracy. The consistency between the present theoretical results and those earlier data-driven findings further supports the validity of the proposed general framework. We further analyze the model with demographic dynamics and show that the basic reproduction number remains the threshold quantity for disease extinction and persistence. Depending on the interface evolution law, the model may admit either a unique globally stable endemic equilibrium or three coexisting endemic equilibria generated by a saddle-node bifurcation, leading to bistability. These results indicate that epidemic outcomes are shaped by both the initial size of the epidemic region and the moving-interface dynamics. Overall, the proposed framework provides a flexible and analytically tractable approach for incorporating spatio-temporal heterogeneity into compartmental epidemic models, with potential applications beyond infectious disease transmission.
\end{abstract}

\begin{keywords}
moving interface, ODE model, spatio-temporal heterogeneity, infectious disease, stability analysis
\end{keywords}

\begin{MSCcodes}
34C60, 92B05
\end{MSCcodes}

\section{Introduction}

Infectious diseases have long posed major threats to global public health, economic stability, and social systems \cite{Bloom2019InfectiousDT, Chakraborty2020COVID19OM, PfenningButterworth2024InterconnectingGT}. 
Various mathematical modeling studies, providing a robust framework for bridging the gap between individual-level interactions and population-level epidemic dynamics, focus on enhancing the understanding of transmission mechanisms, improve predictive accuracy, and ultimately provide a scientific basis for optimizing control strategies \cite{Metcalf2020MathematicalMT, Chen2020AMM}.
As heterogeneity across multiple dimensions \cite{Ke2022DailyLS, Thomas2020SpatialHC, Jentsch2021PrioritisingCV} plays a critical role in capturing complex transmission patterns, numerous mathematical models have been proposed to describe and analyze the impact of population heterogeneity on transmission dynamics \cite{Sambaturu2018RoleOG, Britton2020AMM, He2024ModellingAA, Birrell2016ReconstructingAS, Shen2025DynamicAO, Zhang2020ChangesIC, AcuaZegarra2020ModelingBC, Li2025EffectOB}. 
Among these, reaction-diffusion models play the essential role in modeling spatial heterogeneity  \cite{Allen2008AsymptoticPO, Ge2017InfluenceOC, Song2019ASS, Lou2023MathematicalAO}, which facilitate a qualitative understanding of the spatial spread of infectious diseases.

Notably, although classical reaction-diffusion models account for spatial heterogeneity in transmission potential, they often overlook an important factor: not all susceptibles within the considered region are initially accessible for contact and infection due to spatial structure. Reaction-diffusion models with free-boundary naturally address this limitation by explicitly tracking the moving front of infection, thereby capturing the spatio-temporal evolution of the susceptible population. Du et al. pioneered the development of models describing population diffusion with free boundaries in 2010 \cite{Du2010SpreadingVanishingDI}, and this framework was subsequently extended to SIR-type reaction-diffusion models with free boundaries (local diffusion) \cite{Kim2013AnSE, wang2015TheRS}. Later studies further generalized free-boundary models to incorporate nonlocal diffusion patterns \cite{Cao2018TheDO, Zhao2021DynamicsFA}. 
In recent years, numerous free-boundary model variants have emerged \cite{Feng2021AFM, Wang2025DynamicsOA, Lin2025OnAN}.  

Although existing studies on reaction-diffusion model with free boundary have well characterized the spatial heterogeneity of susceptibles, the complex structure of such models, particularly the infinite-dimensional nature, poses significant challenges for both theoretical analysis and model calibration using high-resolution spatial data, which are often limited in availability.  Instead, homogeneous compartmental models are typically employed for data fitting, scenario analysis, and decision support. However, their predictive accuracy is limited due to the neglect of spatio-temporal heterogeneity. To address this challenge, we previously proposed a model that explicitly embeds the spatio heterogeneity of susceptibles into a homogeneous SIR model \cite{Tang2024ManagingSH}. This framework assumes that only susceptibles in the immediate neighborhood of infectious individuals participate in transmission initially, with more susceptibles becoming involved as the epidemic spreads. The results demonstrated that this approach can accurately fit epidemic time series data and substantially improve prediction accuracy. Nevertheless, the previous modeling approach remained largely phenomenological, with the susceptible recruitment rate prescribed based on intuitive assumptions. Addressing this limitation requires a systematic concept and a general framework for describing susceptible redistribution induced by spatial spread within compartmental ODE models. This gap defines the central focus of the present study.

\begin{figure}[htbp]
	\centering
	\includegraphics[width=0.85\textwidth]{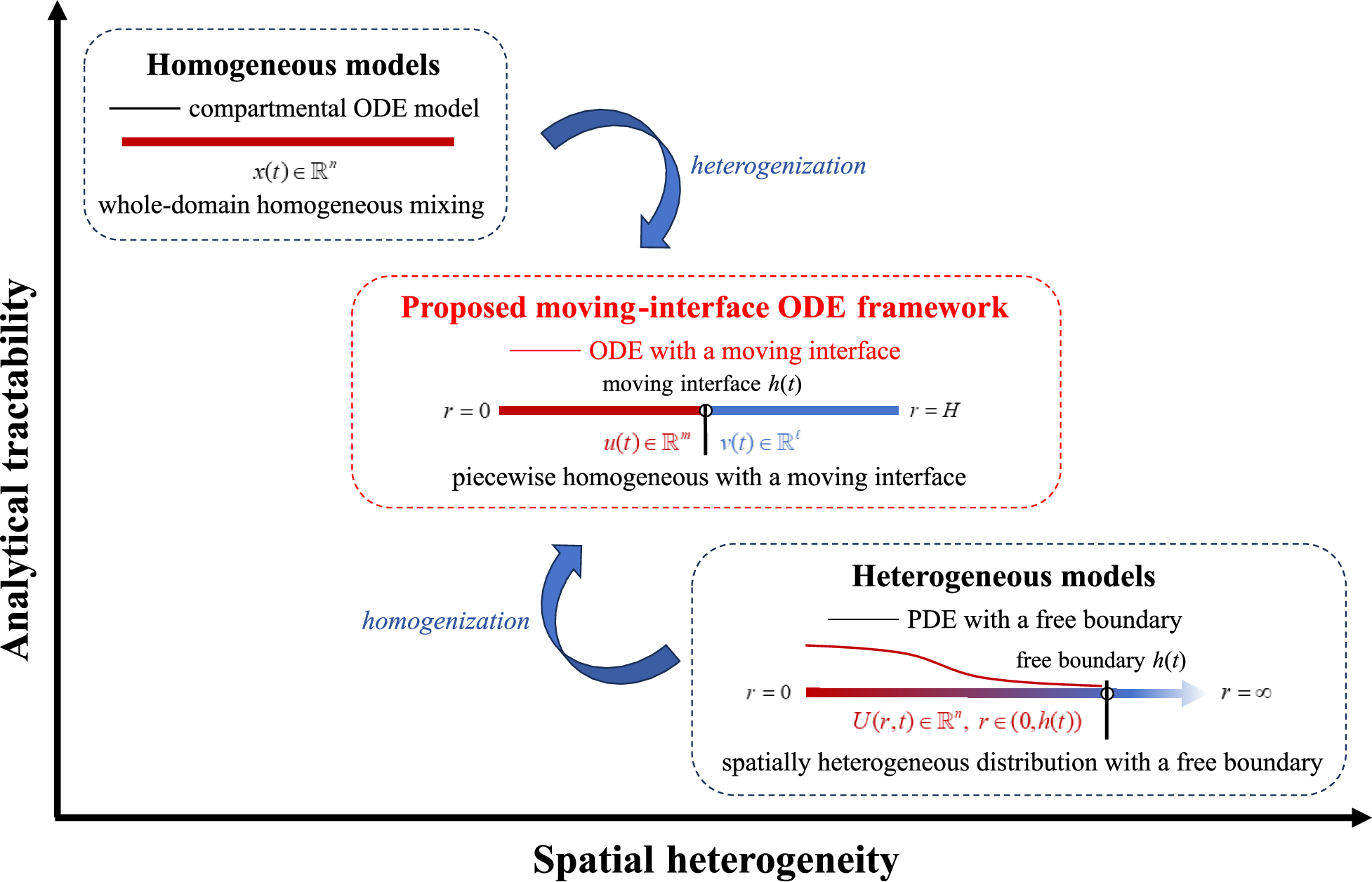}\vspace{-0.2cm}
	\caption{Conceptual diagram of the proposed moving-interface ODE framework. The horizontal axis represents increasing spatial heterogeneity, while the vertical axis represents increasing analytical tractability. Color indicates infection intensity: uniform red denotes homogeneous infection, red gradients denote spatially varying infection density, and blue denotes negligible infection. The point $r=h(t)$ denotes a moving interface in the proposed ODE framework and a free boundary in the PDE framework.}
	\label{fig:framework}
\end{figure}

Inspired by the boundary-evolution idea in free-boundary PDE models, we introduce a moving interface into an ODE-based epidemic modeling framework. This allows us to retain the analytical tractability of compartmental ODE models while accounting for the fact that spatial heterogeneity may prevent all susceptible individuals from being initially involved in the transmission process. As illustrated in \cref{fig:framework}, the proposed framework can be understood from two complementary perspectives. From the viewpoint of classical compartmental ODE models, it extends the usual homogeneous formulation by introducing a moving interface as an additional state variable, thereby allowing the effective transmission region to evolve over time. From the viewpoint of free-boundary PDE models, it can be regarded as a homogenized finite-dimensional representation that retains the idea of a dynamically evolving boundary while avoiding the full infinite-dimensional spatial structure. These two perspectives motivate us to propose the concept of a moving-interface ODE framework, in which a homogeneous ODE system is formulated over a moving domain bounded by a dynamically evolving interface. Therefore, the proposed framework is neither a classical homogeneous ODE model nor a standard free-boundary PDE model, but a distinct finite-dimensional modeling framework that combines the tractability of ODE systems with the ability of moving-interface mechanisms to represent spatial heterogeneity, as shown in \cref{fig:framework}.

The main objective of this study is to introduce the concept of moving-interface ODE model, develop a general framework to model the redistribution of susceptibles induced by interface motion, and investigate how spatial heterogeneity of susceptible population affects epidemic dynamics through specific case studies and theoretical analysis. The rest is organized as follows. Section 2 formulates a general ODE framework with a moving interface to model the spread of infectious diseases. Sections 3 and 4 specify this framework to the SIR model with general moving interface as case studies, and study the dynamic behaviors. Section 5 concludes with a brief discussion.

\section{The General Framework}

In this section, we develop a general framework of the moving-interface ODE model for modeling the transmission of infectious diseases. The generality of the proposed framework is reflected in two aspects. First, it is formulated based on a general class of compartmental models for infectious diseases. Second, the interface dynamic is inspired by and integrates three representative types of free-boundary conditions in the existing literature.

\subsection{Preliminaries}

The proposed moving-interface ODE framework connects classical compartmental ODE modeling with free-boundary modeling ideas. We therefore begin by briefly reviewing the classical compartmental ODE formulation and three representative free boundary conditions.

The homogeneous compartmental models of infectious disease transmission can be written as the following general form:
\begin{equation}\label{2.1}
(u^i)' = f^i(\boldsymbol{u}) = \mathcal{F}^{i}(\boldsymbol{u}) - \mathcal{V}^{i}(\boldsymbol{u}), \quad i = 1, \ldots, n.
\end{equation}
$u^i$ denotes the population size in the $i$th compartment, and $f^i(\boldsymbol{u})$ represents its rate of change due to disease transmission and demographic processes. In particular, $\mathcal{F}^i(\boldsymbol{u})$ is the input rate of newly infected individuals in the $i$th compartment. The remaining transitions are represented by $\mathcal{V}^i(\boldsymbol{u}) = (\mathcal{V}^i)^{-}(\boldsymbol{u}) - (\mathcal{V}^i)^{+}(\boldsymbol{u})$, where $(\mathcal{V}^i)^{+}(\boldsymbol{u})$ denotes the rate at which individuals enter compartment $i$ by other means, including demographic processes, while $(\mathcal{V}^i)^{-}(\boldsymbol{u})$ denotes the rate at which individuals leave compartment $i$ due to transitions to other compartments or demographic processes \cite{van2002Reproduction}.

Free boundary problems constitute an important class of PDEs, originating from the classical Stefan problem, which was first introduced by Josef Stefan to describe phase transition processes such as the melting of ice \cite{rubinshteuin1971stefan}. Inspired by this framework, Lin introduced the Stefan condition into the predator-prey system to characterize the diffusion of predator populations with moving boundaries \cite{Lin2007freeboundary}. Three representative types of free-boundary conditions are commonly considered: local, nonlocal, and weighted nonlocal conditions.

The first type is the local free boundary condition, because this type of condition attributes the expansion speed of the boundary solely to the local gradient of population density at the boundary. Considering one-sided diffusion of the boundary in one-dimensional space and letting $x=h(t)$ be the boundary at time $t$. Assuming that the random diffusion rate is $d$, the population flux through the boundary $x=h(t)$ during $[t,t+\Delta t]$ is $K\Delta t=-d\frac{\partial u}{\partial x}\Delta t$ with $u$ being the population density, based on Fick's first law. These individuals therefore drive the boundary to expand from $x=h(t)$ to $x+\Delta x=h(t+\Delta t)$, leading to
$$-d\frac{\partial u}{\partial x}\Delta t=p(h(t+\Delta t)-h(t)),$$
where $p$ is the function characterizing population flux to the change in the boundary with $p(0)=0$.
Expanding $p$ in a Taylor series at $\Delta x=0$ and letting $\Delta t\to0$, we have
$$-d\frac{\partial u}{\partial x} = p'(0)h'(t).$$
Therefore, the evolution equation for the boundary is given by
$$h'(t)=-\mu_su_x(t,h(t)),$$
where the constant $\mu_s=d/p'(0)$ represents the mobility of the population in the newly invaded region. A similar derivation holds for population diffusion in a high-dimensional radially symmetric space \cite{Bunting2012SpreadingSR}. 
Due to the radial symmetry of the space, $r=|x|$, i.e. $u(t,x)=u(t,r)$ and 
$h'(t)=-\mu_su_r(t,h(t)).$
From the perspective of the modeling process, this local free boundary equation is suitable for describing infectious diseases that gradually spread outward locally.

A natural extension is the nonlocal free boundary condition.  Reaction–diffusion models with nonlocal boundary dynamics were proposed \cite{Cao2018TheDO}, motivated by the formulation of nonlocal diffusion operators in reaction–diffusion equations defined on fixed spatial domains. The nonlocal diffusion operator on a fixed domain $\mathbb{R}$ takes the form
$$\mathcal{L}[u]=\int_{\mathbb{R}}J(x-y)u(t,y)dy-u(t,x),$$
where $J(x)$ is a spatial kernel function. Analogously, the nonlocal operator in the free boundary model can be defined as
$$\mathcal{L}^f[u]=\int_{g(t)}^{h(t)}J(x-y)u(t,y)dy-u(t,x),$$
where $[g(t),h(t)]$ denotes the spatial domain occupied by the population. 
Assuming that the expansion speed of the moving boundary is proportional to the population flux across it, with proportionality constant $\mu_s$, the evolution of the boundary under the nonlocal condition can be written as follows:
\begin{equation}\nonumber
    \begin{aligned}
        g'(t)  = -\mu_s\smallint_{g(t)}^{h(t)}\smallint_{-\infty}^{g(t)} J(x-y)u(t,x)dydx,\quad
         h'(t) = \mu_s\smallint_{g(t)}^{h(t)}\smallint_{h(t)}^{+\infty} J(x-y)u(t,x)dydx.
    \end{aligned}
\end{equation}
In view of nonlocal diffusion, this boundary condition is applicable to the spread of infectious diseases through transportation networks.

A further generalization is the nonlocal weighted free boundary condition \cite{Feng2021AFM}. In contrast to the equations with nonlocal diffusion, this framework assumes that the population undergoes local diffusion while employing a nonlocal weight function to characterize the contribution of all individuals within the boundary to the evolution of the boundary. The corresponding evolution equation of the boundary is of the following form
$$h'(t) = \mu_s \int_0^{h(t)}u(t,x)w(h(t)-x)dx,$$
where $w(h(t)-x)$ denotes the weight function which assumes that the weight of the contribution for individual at location $x$ depends on the distance from $x$ to the boundary $h(t)$.  Moreover, the weight functions usually consist of two sub-functions for describing the expansion effect and the contraction effect of the population on the boundary, respectively. The shrinkage of boundary can be more reasonable for describing diffusion in socialized populations, as such populations sometimes aggregate due to social interactions, and has been applied to modelling the spatial transmission of infectious disease \cite{Wang2025DynamicsOA}.

\subsection{Model formulation}
Consider one-sided interface motion in a one dimensional spatial domain and let $h(t)$ denote the interface. This interface partitions the domain into two dynamically evolving subregions: the epidemic region $[0,h(t))$ and the non-epidemic region $[h(t),H]$. With the purpose of considering the spatial heterogeneity under the ODE framework, we have the following key assumptions:

\begin{assumption}\label{a:1}
Within each of the two subregions, the population is homogenously mixed. 
\end{assumption}

\begin{assumption}\label{a:2}
All disease-related compartments only exist in the epidemic region $[0,h(t))$, where disease transmission occurs. The non-epidemic region $[h(t),H]$ contains only susceptible individuals and does not directly participate in transmission.
\end{assumption}

\begin{assumption}\label{a:3}
The interface motion is driven by the infectious compartments, while cross-interface movement is restricted to susceptible individuals.
\end{assumption}

Let $\boldsymbol{u} = \left( u^{1}, \ldots, u^{n} \right)^{\mathrm{T}}$ denote the population densities of the $n$ compartments located in the region $(0,h(t))$, where the population is divided into different compartments according to the infection status. Let $S^v$ denote the density of susceptible individuals located in the region $(h(t),H)$, which are away from the infection sources and are not directly involved in the infection process. 

Based on the above assumptions, the evolution of these variables can be governed by ordinary differential equations. The dynamics of $\boldsymbol{u}$ are decomposed into two components: one describes the changes induced by infection and demographic processes, represented by $\boldsymbol{f}^u(\boldsymbol{u}, h)$; the other describes the changes caused by cross-interface susceptible transfer and density redistribution, represented by $\boldsymbol{g}^u(\boldsymbol{u}, S^v, h)$. Similarly, the evolution of $S^v$ is governed by two components, denoted by ${f}^v( S^v, h)$ and ${g}^v(\boldsymbol{u}, S^v, h)$. Therefore, the general framework for the moving-interface ODE model for infectious disease transmission has the following form: 
\begin{equation}\label{2.2}
\left\{
\begin{array}{ll}
{\boldsymbol{u}}' = \boldsymbol{g}^{u}(\boldsymbol{u},S^v,h) + \boldsymbol{f}^{u}(\boldsymbol{u},h), & x\in (0,h(t)), \\
(S^v)' = {g}^v(\boldsymbol{u},S^v,h) + {f}^v(S^v, h), & x\in (h(t),H), \\
{h}' = \theta(\boldsymbol{u},S^v,h).
\end{array}
\right.
\end{equation}
Here, $H$ denotes the maximal spatial extent of the study region and is assumed to be finite, i.e., $H<\infty$. Bounded domain settings are used to simultaneously consider the expansion and contraction of epidemic regions in the model. When only the expansion is considered, the proposed framework can be extended to unbounded domains.

Next, we provide the general process for defining the functions of all the terms in model \cref{2.2}. Note that the general forms of $\boldsymbol{f}^u$ and ${f}^v$ can be directly obtained from the standard compartmental model in \cref{2.1}. We therefore focus on deducing the forms of $\boldsymbol{g}^u$, ${g}^v$, and $\theta(\boldsymbol{u},S^v,h)$. 
Set
$$\boldsymbol{u} = \left( u^{S}, \boldsymbol{u^{I}}, \boldsymbol{u^{R}} \right)^\mathrm{T}.$$
$u^{S}$ is the population density of the susceptible compartment, $\boldsymbol{u}^I$ is the population density of the infected compartments, $\boldsymbol{u^{R}}$ is the population density of the other compartments including the compartment with immunity to the disease. 

By multiplying the compartmental densities by the length of the epidemic region, $\boldsymbol{u}(t) h(t)$ gives the total populations of the corresponding compartments within the epidemic region. Similarly, $S^v(t)(H-h(t))$ gives the total susceptible population in the non-epidemic region at time $t$. Based on the above assumptions, the population changes induced by interface motion over a short time interval $\Delta t$ are given by
\begin{equation*}
\begin{aligned}
    {u}^S(t+\Delta t)h(t+\Delta t) - {u}^S(t)h(t)&= S^v(t)[\Delta h]_+ - u^S(t)[\Delta h]_-,\\
    \boldsymbol{u}^I(t+\Delta t)h(t+\Delta t) - \boldsymbol{u}^I(t)h(t)&= \boldsymbol{0}, \\
    \boldsymbol{u}^R(t+\Delta t)h(t+\Delta t) - \boldsymbol{u}^R(t)h(t)&= \boldsymbol{0},\\
    S^v(t+\Delta t)(H-h(t+\Delta t)) - S^v(t)(H-h(t)) &= -S^v(t)[\Delta h]_+ + u^S[\Delta h]_-,
\end{aligned}
\end{equation*}
where 
$$\Delta h=h(t+\Delta t)-h(t), \qquad [x]_+=\max(x,0), \qquad [x]_-=\max(-x,0).$$
Only susceptible individuals can move across the interface, then the total populations of all other disease-related compartments within the epidemic region remain unchanged. In addition, considering that populations are redistributed to a homogeneous state immediately after cross-interface transfer based on \cref{a:1}, the change rate of the population density, represented by $\boldsymbol{g}^u$ and $\boldsymbol{g}^v$, satisfy:
\begin{equation}\label{2.3}
\boldsymbol{g}^{{u}} = \left(\frac{S^v-u^S}{h}[h']_+,\ -\frac{\boldsymbol{u}^I}{h}h',\ -\frac{\boldsymbol{u}^R}{h}h' \right)^\mathrm{T},\qquad
{g}^{{v}} = \frac{u^S-S^v}{H-h}[h']_-.
\end{equation}

We then focus on developing the mechanistic form of the evolution equation $h' = \theta(\boldsymbol{u},S^v,h)$ for moving interface in model \cref{2.2}, inspired by existing variants of the free boundary equations in reaction-diffusion equations. Inspired by the idea that the boundary speed in free boundary models is related to the population flux near the moving boundary \cite{Bunting2012SpreadingSR}, we assume that the interface speed in the proposed ODE framework is driven by an aggregate infectious pressure near the moving interface. This pressure depends not only on the density of infectious individuals within the epidemic region, but also their movement propensities at different spatial scales, including short-range local movement and long-range movement. Therefore, the moving interface in \cref{2.2} evolves according to this scale-dependent aggregate infectious pressure. In particular, long-range movements are more likely to be detected and contained, thereby generating a containment-induced contraction of the epidemic region, whereas short-range local movements are harder to monitor and may silently amplify transmission, thereby promoting its expansion \cite{Wang2025DynamicsOA}. Consequently, the aggregate infectious pressure is formulated as the net effect of the two opposing components.

We introduce the short-range probability kernel $J_s$ and the long-range probability kernel $J_l$, which typically satisfy the following properties:
\begin{enumerate}
    \item $J_s,J_l\in C((-\infty,\infty))$ are non-negative, non-trivial even functions;
    \item $J_s(x)$ and $J_l(x)$ are both non-increasing functions of $|x|$;
    \item $\int_{-\infty}^{\infty}J_s(x)dx = \int_{-\infty}^{\infty}J_l(x)dx = 1$;
    \item $J_s(0)\geq J_l(0)$; $J_s(x)\leq J_l(x)$ for $|x|\gg1$.
\end{enumerate}
The aggregate infectious pressure is therefore decomposed into two components, denoted by $M_s(t)$ and $M_l(t)$, respectively, which are given by
\begin{equation}\nonumber
    \begin{aligned}
        M_s(t) &= \left\|\boldsymbol{u}^{I}(t)\right\|_1 \int_0^{h(t)}\int_{h(t)}^{H}J_s(y-x)\,dy\,dx,  \\
        M_l(t) &= \left\|\boldsymbol{u}^{I}(t)\right\|_1\int_0^{h(t)}\int_{h(t)}^{H}J_l(y-x)\,dy\,dx.
    \end{aligned}
\end{equation}
Let $\mu_s,\mu_l\in(0,1)$ measure the responsiveness of the moving interface to short- and long-range infectious pressures, respectively. The interface evolution is then modeled as
\begin{equation}\label{2.4}
\begin{aligned}
     h'(\boldsymbol{u}^I,h) &= \mu_sM_s-\mu_lM_l  \\
     &= \left\|\boldsymbol{u}^{I}(t)\right\|_1\textstyle\int_0^{h(t)}\int_{h(t)}^{H}\mu_sJ_s(y-x)-\mu_lJ_l(y-x)dydx
     := \left\|\boldsymbol{u}^{I}(t)\right\|_1\phi(h),
\end{aligned}
\end{equation}
Here, $\mu_s M_s$ represents the short-range infectious pressure that drives interface expansion, whereas $\mu_l M_l$ represents the long-range infectious pressure that promotes interface contraction.

The general moving-interface law in \cref{2.4} can be viewed as an ODE analogue of the three free boundary conditions reviewed above. The correspondence is therefore formal rather than exact, as spatial distribution is not included. In its general form, \cref{2.4} resembles a nonlocal weighted condition. When $\mu_l = 0$, it reduces to a nonlocal form, and the following lemma shows that it can further take a local form under appropriate assumptions.

\begin{lemma}\label{lemma:2.1}
    Assume that the kernel $J_s$ is scaled by a small parameter $\epsilon>0$ in the sense that
    $$J_s^{\epsilon}(z)=\frac{1}{\epsilon^2}J_s(\frac{z}{\epsilon}).$$
    When $M_2(t)= 0$, the moving interface equation \cref{2.4} reduces to a homogeneous version of the local Stefan condition as $\epsilon\to0$.
\end{lemma}
\begin{proof}
    When $M_2(t)=0$, the equation \cref{2.4} with scaled kernel $J^\epsilon_s$ is given by
    $$(h^\epsilon)'(\boldsymbol{u}^I,h) = \mu_s\left\|\boldsymbol{u}^{I}(t)\right\|_1\int_0^{h(t)}\int_{h(t)}^{H}J_s^\epsilon(y-x)dydx.$$
    Let $y=h(t)+\epsilon w$ with $w\in[0,(H-h)/\epsilon]$. Then
    $$(h^\epsilon)'(\boldsymbol{u}^I,h) = \mu_s\left\|\boldsymbol{u}^{I}(t)\right\|_1\int_0^{h(t)}\int_0^{(H-h)/\epsilon}\frac{1}{\epsilon}J_s(\frac{h(t)+\epsilon w-x}{\epsilon})dwdx.$$
    Let $r(t)=\frac{h(t)-x}{\epsilon}$. It follows that
    \begin{equation}\nonumber
    \begin{aligned}
    (h^\epsilon)'(\boldsymbol{u}^I,h) 
    & = \frac{1}{\epsilon}\mu_s\left\|\boldsymbol{u}^{I}(t)\right\|_1\textstyle\int_0^{h(t)/{\epsilon}}\int_0^{(H-h)/\epsilon} J_s(r+w)\epsilon dwdr\\
    &= \mu_s\left\|\boldsymbol{u}^{I}(t)\right\|_1\textstyle\int_0^{h(t)/{\epsilon}}\int_{r}^{r+(H-h)/\epsilon} J_s(z) dzdr.
    \end{aligned}
    \end{equation}
    Denoting $C_1:=\int_0^\infty zJ_s(z)dz<+\infty$ and applying Fubini’s theorem to interchange the order of integration, we obtain
    \begin{equation}\nonumber
    \begin{aligned}
    \lim_{\epsilon\to0}(h^\epsilon)'(\boldsymbol{u}^I,h) 
    &= \mu_s\left\|\boldsymbol{u}^{I}(t)\right\|_1\textstyle\int_0^{\infty}\int_{r(t)}^\infty J_s(z) dzdr
    = \mu_s\left\|\boldsymbol{u}^{I}(t)\right\|_1\textstyle\int_0^{\infty}\int_{0}^z J_s(z) drdz\\
    & := C_1\mu_s\left\|\boldsymbol{u}^{I}(t)\right\|_1, ~\text{for} ~h\in(0,H).
    \end{aligned}
    \end{equation}
    In homogeneous models such as \cref{2.2}, the spatial gradient term $u_x(t,h(t))$ in the local Stefan condition is unavailable and is therefore replaced by the density difference $\left\|\boldsymbol{u}^{I}(t)\right\|_1$. This completes the proof.
\end{proof}

In summary, model \cref{2.2} constitutes a general moving-interface ODE framework for infectious disease transmission. The framework combines three components: the compartmental epidemic dynamics obtained from \cref{2.1}, the density redistribution induced by interface motion given in \cref{2.3}, and the moving-interface evolution specified by \cref{2.4}. Combining these components, we obtain the following complete moving-interface ODE system:
\begin{equation}\label{2.5}
\left\{
\begin{array}{ll}
({u}^S)' = \frac{S^v-u^S}{h}[h']_+ + {f}^{u^S}(\boldsymbol{u},h), & x\in (0,h(t)), \\[4pt]
(\boldsymbol{u}^I)' = -\frac{\boldsymbol{u}^I}{h}h' + \boldsymbol{f}^{{u}^I}(\boldsymbol{u},h), & x\in (0,h(t)), \\[4pt]
(\boldsymbol{u}^R)' = -\frac{\boldsymbol{u}^R}{h}h' + \boldsymbol{f}^{{u}^R}(\boldsymbol{u},h), & x\in (0,h(t)), \\[4pt]
(S^v)' = \frac{u^S-S^v}{H-h}[h']_- + {f}^v(S^v,h), & x\in (h(t),H), \\[4pt]
h' = \left\|\boldsymbol{u}^{I}(t)\right\|_1\phi(h).
\end{array}
\right.
\end{equation}
Because \cref{2.5} contains the factors $1/h$ and $1/(H-h)$, its well-posedness depends on the behavior of the interface evolution equation. In the next subsection, we examine the properties of the function $\phi$ and introduce a biologically motivated assumption to exclude possible singularities. This analysis justifies the feasible range $h\in(0,H]$ and then ensures that \cref{2.5} is well defined.

\subsection{Properties of interface dynamic equation}
It follows from \cref{2.4} that the properties of the evolution of the interface mainly depend on the function $\phi(h)$. Consider the function $\phi(h)$ in \cref{2.4} on the finite space $[0,H]$ and  denote
\begin{equation}\label{2.6}
\begin{aligned}
    \phi(h) &=\textstyle\int_0^{h(t)}\int_{h(t)}^H F(y-x)dydx,\ h\in[0,H],\\
    F(x) &=\mu_sJ_s(x)-\mu_lJ_l(x),\ x\in[-H,H].
\end{aligned}
\end{equation}
Obviously, $\phi(0)=\phi(H) = 0$ and $\phi(h)$ is symmetric about $h = H/2$. 
Considering the properties of $J_s$ and $J_l$, it is reasonable to make the following assumption:

\begin{assumption}\label{a:4}
Assume $F(x)$ has at most one zero on $[0,H]$.
\end{assumption}

Based on \cref{a:4}, $F(x)\leq 0~(\geq 0)$ if $F(x)$ has no zeros. If $F(x)$ has a unique zero $x^*\in[0,H]$, it follows from \cref{2.6} that $F(x)>0$ for $x\in(0,x^*)$, $F(x^*)=0$, and $F(x)<0$ for $x\in(x^*,H)$. 
For any $h\in[0,H]$, a direct computation gives
\begin{equation}\label{2.7}
    \phi'(h) = \int_0^{H-h}F(z)dz - \int_0^h F(z)dz.
\end{equation}
Let $\tilde{F}(h) = \int_0^h F(z)dz$. Then we have $\phi'(h) =\tilde{F}(H-h) - \tilde{F}(h)$ and $\phi'(h)=-\phi'(H-h)$, which imply that $h = H/2$ is always a zero of $\phi'(h)$. We do not consider the degenerate case in which $\tilde{F}(H-h)=\tilde{F}(h)$ (that is, $x^*=H/2$) leads to $\phi(h)\equiv 0$. Consequently, the sign of $F(x)$ ensures that $\phi'(h)=0$ has at most three zeros and $\phi(h)=0$ has at most four zeros.
In terms of the symmetry of $\phi(h)$, there are generally six possible cases as listed in \cref{tab:1}.
%

\begin{table}[h]
\centering
\caption{Six possible patterns of the monotonicity of $\phi(h)$.}
\label{tab:1}

\small
\setlength{\tabcolsep}{4pt}
\renewcommand{\arraystretch}{1.25}

\begin{tabular}{|C{0.8cm}|C{5.1cm}|C{2.2cm}|C{2.8cm}|}
\hline
Cases
&
Conditions
&
Zeros of $\phi(h)$
&
Diagram of $\phi(h)$
\\
\hline

\tcell{1}
&
\mcell{\phi'(0)>0,\; x^*>\frac{H}{2},\; \phi\!\left(\frac{H}{2}\right)>0}
&
\mcell{0,H}
&
\diagfig{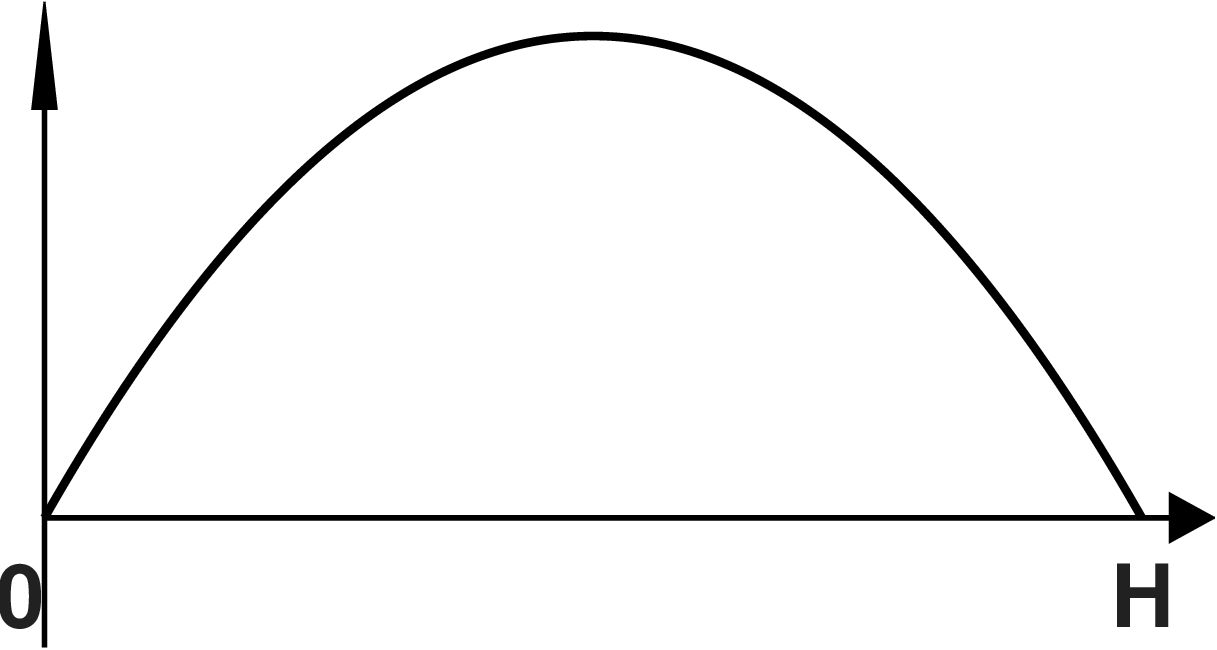}
\\
\hline

\tcell{2}
&
\mcell{\phi'(0)>0,\; x^*<\frac{H}{2},\; \phi\!\left(\frac{H}{2}\right)>0}
&
\mcell{0,H}
&
\diagfig{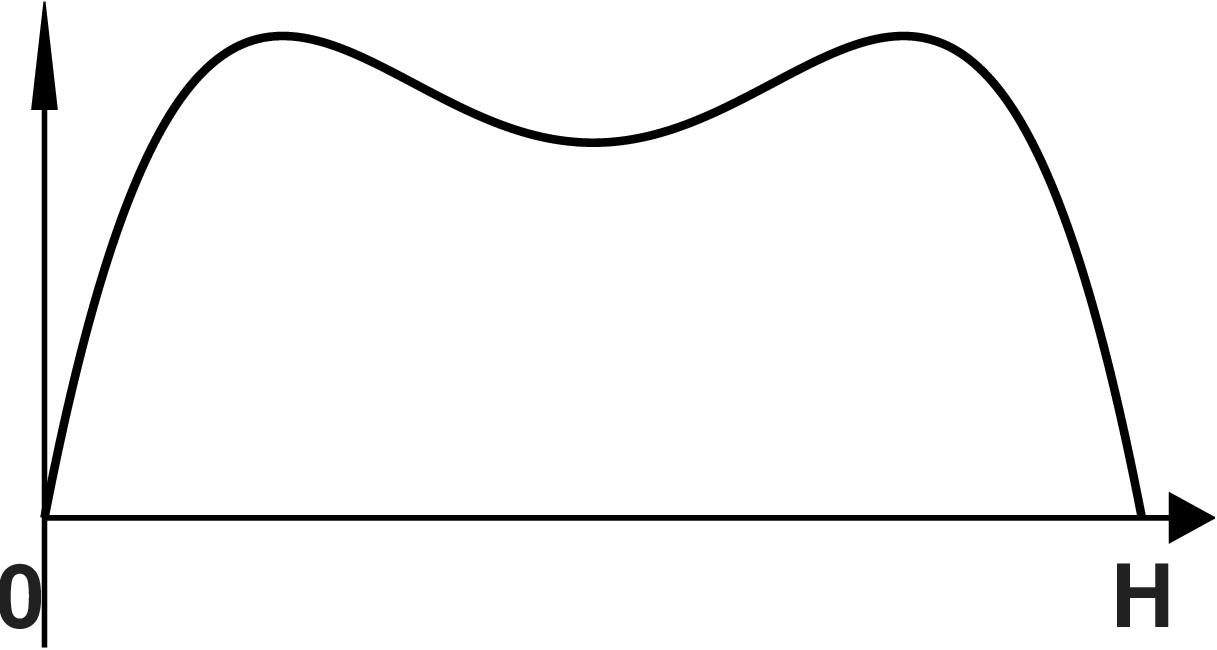}
\\
\hline

\tcell{3}
&
\mcell{\phi'(0)>0,\; x^*<\frac{H}{2},\; \phi\!\left(\frac{H}{2}\right)<0}
&
\mmcell{0,h_1,h_2,H \\ h_1+h_2=H}
&
\diagfig{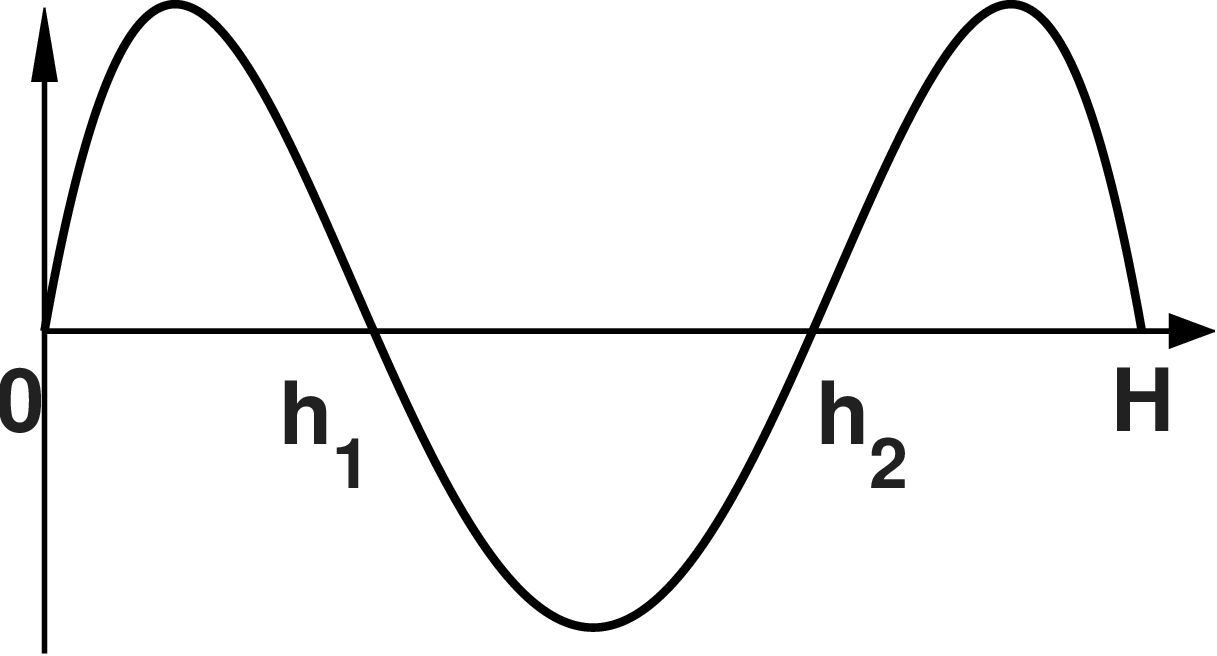}
\\
\hline

\tcell{4}
&
\mcell{\phi'(0)<0,\; x^*<\frac{H}{2},\; \phi\!\left(\frac{H}{2}\right)<0}
&
\mcell{0,H}
&
\diagfig{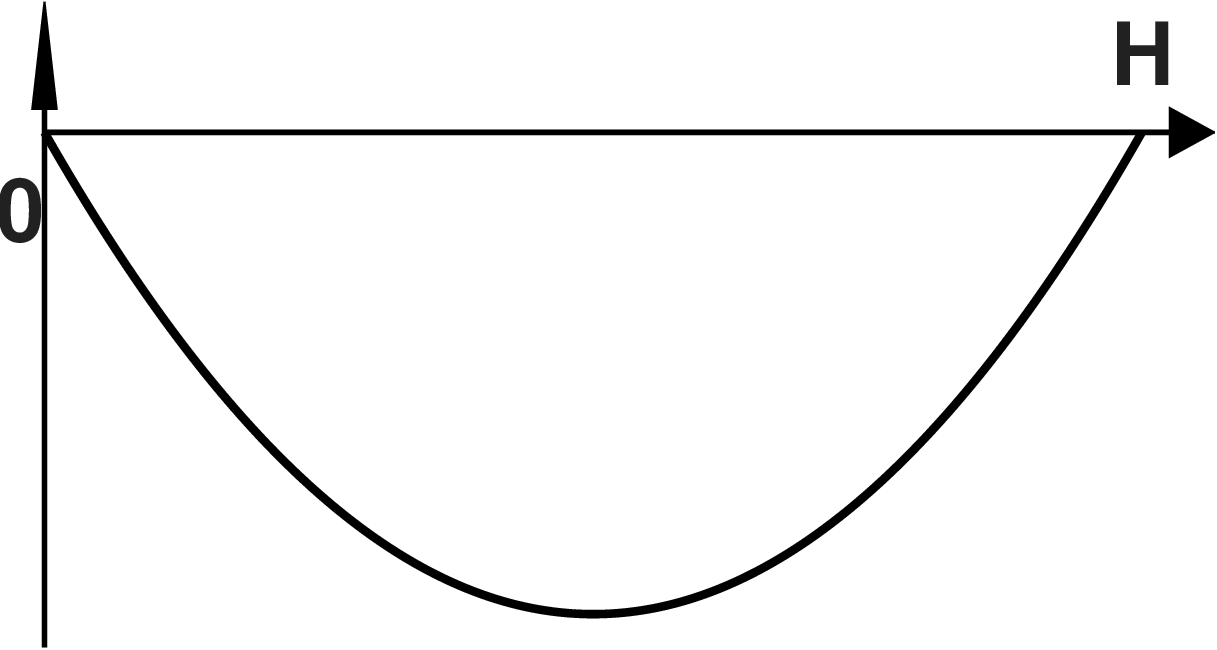}
\\
\hline

\tcell{5}
&
\mcell{\phi'(0)<0,\; x^*>\frac{H}{2},\; \phi\!\left(\frac{H}{2}\right)<0}
&
\mcell{0,H}
&
\diagfig{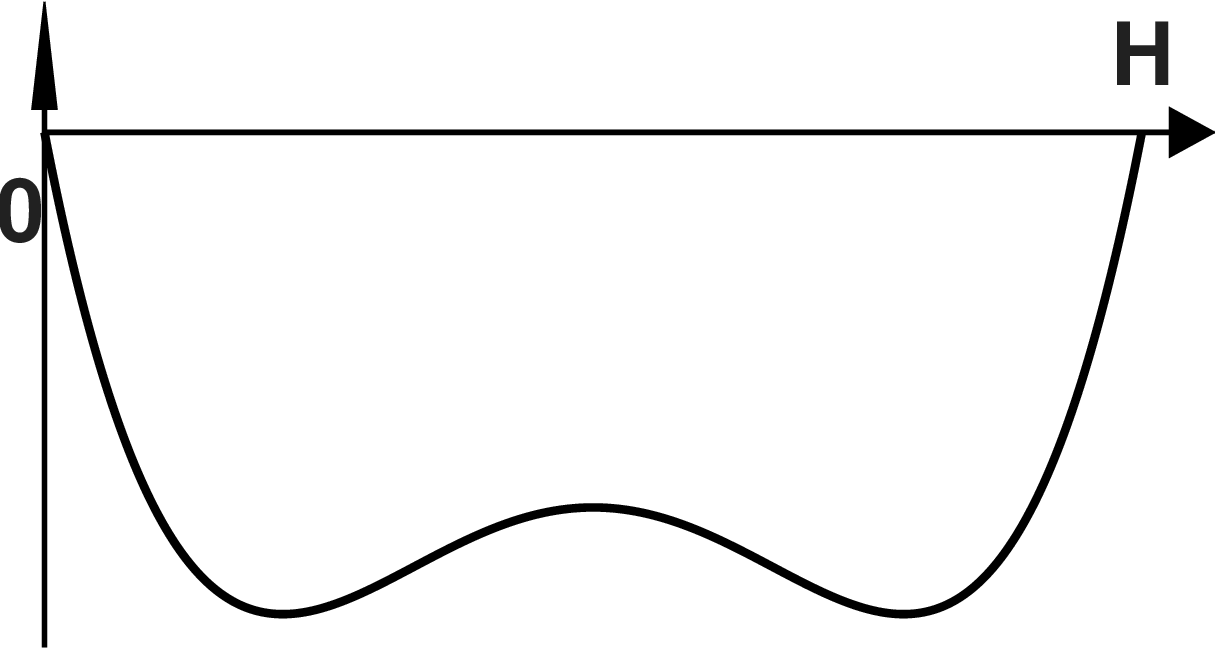}
\\
\hline

\tcell{6}
&
\mcell{\phi'(0)<0,\; x^*>\frac{H}{2},\; \phi\!\left(\frac{H}{2}\right)>0}
&
\mmcell{0,h_1,h_2,H \\ h_1+h_2=H}
&
\diagfig{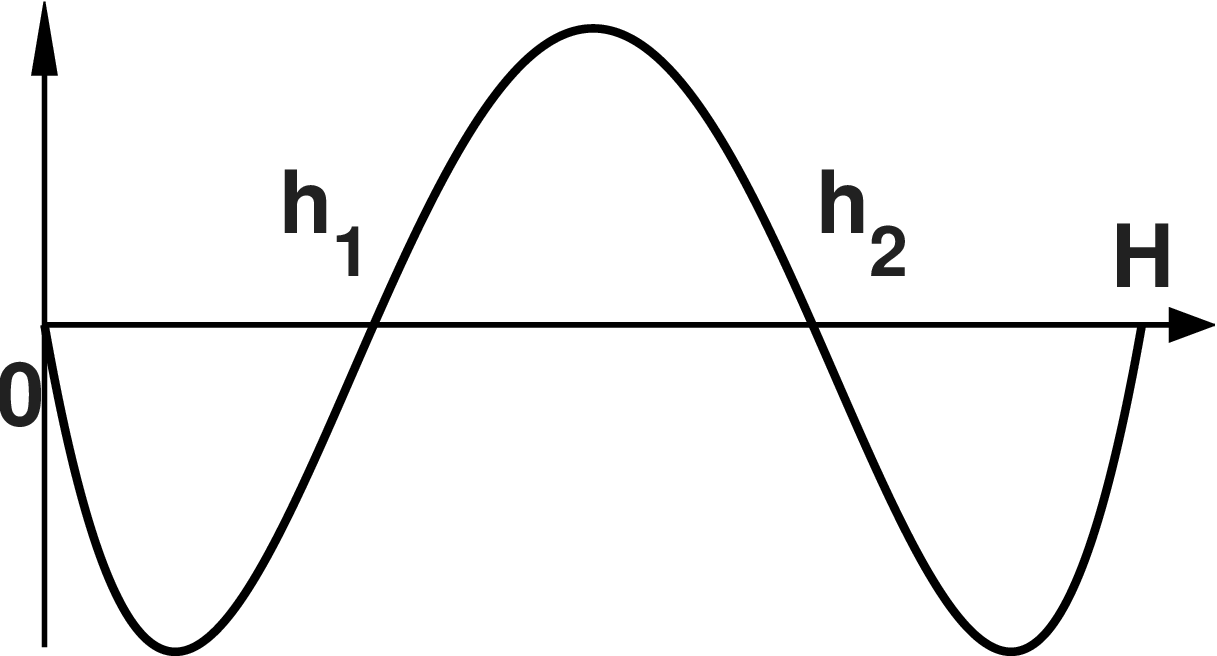}
\\
\hline
\end{tabular}
\end{table}

It follows from Cases 4--6 in \cref{tab:1} that $\phi(h)<0$ when $h$ is sufficiently close to zero from the right. Hence, if infected individuals are present, i.e., $\left\|u^I(t)\right\|_1>0$, the interface velocity satisfies $h'=\left\|u^I(t)\right\|_1\phi(h)<0$ for small positive $h$. This means that an already small epidemic region would continue to shrink, which may lead to an unreasonable concentration of infected and recovered individuals. To exclude this behavior, we impose the following biologically motivated assumption.

\begin{assumption}\label{a:5}
  Assume $\phi'(0) > 0$.
\end{assumption}

\Cref{a:5} helps to control the singularity of \cref{2.5} near $h=0$. By the equation $h'=\left\|u^I(t)\right\|_1\phi(h)$, the potentially singular factor can be written as $\phi(h)/h$. Since $\phi(0)=0$ and $\phi(h)$ is differentiable at $h=0$, we have
$$\lim_{h\to 0^+}\phi(h)/h=\phi'(0)<+\infty.$$
Consequently, the terms $\phi(h)/h$ in \cref{2.5} do not generate a singularity near $h=0^+$.
With \cref{a:5}, $\phi(h)$ can take only three possible cases, i.e. Case 1, Case 2 and Case 3 in \cref{tab:1}, where the properties of $\phi$ are summarized as follows:
\begin{enumerate}
    \item Case 1 (Case 2). $\phi(0) = \phi(H) = 0;\ \phi(h)>0$ for $h\in(0,H)$.
    \item Case 3. $\phi(0) = \phi(H) = 0;\ \phi(h)>0$ for $h\in(0,h_1)\cup(h_2,H);\ \phi(h)<0$ for $h\in(h_1,h_2).$ In addition, $h_1$ and $h_2$ are symmetric about $H/2$.
\end{enumerate}
The admissible cases also prevent the possible singularity of $[h']_-/(H-h)$ in \cref{2.5}. Since $h'=\left\|u^I(t)\right\|_1\phi(h)$, $[h']_-$ is present only when $\phi(h)<0$. In Cases 1 and 2 of \cref{tab:1}, $\phi(h)>0$ on $(0,H)$, so $[h']_-=0$. In Case 3, $\phi(h)<0$ for $h\in (h_1,h_2)$ with $h_2<H$, hence $H-h>0$ whenever $[h']_->0$. Therefore, the term $[h']_-/(H-h)$ does not introduce any singularity. Combining the above arguments, the model \cref{2.5} is well defined for $0<h\le H$. \vspace{0.3cm}

Utilizing the above properties, in the following sections we investigate how the spatio-temporal heterogeneity influences the transmission dynamics of infectious diseases by specifying the general framework to the SIR compartment model while retaining the general form of the moving interface.


\section{Model without demographic dynamics}

Letting $\boldsymbol{u}=(S,I,R)$ in the general framework \cref{2.2}, we consider the following special system on the finite space $[0,H]$ in this section
\begin{equation}\label{3.1}
\left\{
\begin{array}{ll}
S' = \frac{S^v-S}{h}[h']_+ - \beta SI, & x\in (0,h(t)), \\[4pt]
I' =  -\frac{I}{h}h' + \beta SI - \gamma I, & x\in (0,h(t)), \\[4pt]
R' =  -\frac{R}{h}h' + \gamma I,      & x\in (0,h(t)), \\[4pt]
(S^v)' = \frac{S-S^v}{H-h}[h']_-,    &x \in (h(t),H),  \\[4pt]
h' = I\phi(h),
\end{array}
\right.
\end{equation}
where $S(t)$, $I(t)$, $R(t)$ denote the densities of susceptible, infected, and recovered individuals in epidemic region $(0,h(t))$, respectively. Here, $\beta$ and $\gamma$ denote the transmission rate and recovery rate per unit length, respectively.

Without losing generality, we assume the initial conditions of model \cref{3.1} satisfy
\begin{equation*}
    \begin{aligned}
        & S(0)=S_0>0, \qquad I(0)=I_0>0, \qquad R(0)=R_0=0, \\
        & S^v(0)=S_0+I_0+R_0=N_0,  \qquad  0< h(0)=h_0\leq H.
    \end{aligned}
\end{equation*}
A straightforward analysis shows that system \cref{3.1} admits the positively invariant set
\begin{equation*}
\Omega_1 =  \left\{ (S,I,R,S^v,h)\in\mathbb{R}_+^5 \;\middle|\;
\begin{aligned}
    & S\leq S^v,\quad 0<h\leq H,\\
    & Sh+Ih+Rh+S^v(H-h)=N_0H
\end{aligned}
\right\}.
\end{equation*}
where $h>0$ due to \cref{a:5}.

\begin{remark}\label{re:3.1}
We choose $\mu_l=0$ and 
\begin{equation}\nonumber
    J_s(x)=
    \left\{
    \begin{array}{ll}
        \frac{1}{2H}, & x\in[-H,H], \\[4pt]
         0,& otherwise.
    \end{array}
    \right.
\end{equation}
Then $\phi(h)=\frac{\mu_s}{2H}h(H-h)>0$ and hence $h'=I\phi(h)\geq 0$. The density-based formulation \cref{3.1} is equivalent to the following population-size-based formulation:
\begin{equation}\label{3.2}
\left\{
\begin{array}{ll}
S_e' = kIS_r - \bar{\beta} S_eI,  \\[4pt]
I' =   \bar{\beta} S_eI - \gamma I,  \\[4pt]
R' =   \gamma I,      \\[4pt]
S_r' = -kIS_r.
\end{array}
\right.
\end{equation}
Here, $k=\mu_s/2H,~\bar{\beta}=\beta/h,~h'=I\phi(h)/h$ where we rewrite $(Sh,Ih,Rh,S^v(H-h))$ as $(S_e,I,R,S_r)$ for simplicity. Therefore, system \cref{3.2} takes the same form as the specific model proposed in \cite{Tang2024ManagingSH}, which only represents the expansion of the moving interface. The model was shown to provide a satisfactory fit to COVID-19 data and improves the prediction of the final size (attack rate) by $18.6\%$ compared to the classical homogeneous SIR model. Moreover, numerical results indicate that spatial heterogeneity in the susceptible population can reduce both the epidemic peak and the herd immunity threshold. \vspace{0.3cm}
\end{remark}

Motivated by these observations, we focus here on a theoretical analysis of the effects of the heterogeneity in the susceptible population on the final size and herd immunity, based on the SIR model with a general moving interface, i.e., system \cref{3.1}. 

\subsection{Final size}

Transforming the density-based formulation of \cref{3.1} to population based formulation, we obtain
\begin{equation}\label{3.3}
\left\{
\begin{array}{ll}
(Sh)' = S^v[h']_+ - S[h']_- - \beta SIh, \\[4pt]
(Ih)' =   \beta SIh - \gamma Ih,  \\[4pt]
(Rh)' =   \gamma Ih,      \\[4pt]
A' = -S^v[h']_+ + S[h']_-,   \\[4pt]
h' = I\phi(h),
\end{array}
\right.
\end{equation}
where $A=S^v(H-h)$ for simplicity. When $h_0=H$, the initial epidemic region already occupies the entire study domain. Since $\phi(H)=0$, the interface remains fixed, so that $h(t)\equiv H$ and $A(t)\equiv 0$. In this limiting case, model \cref{3.3} reduces to the classical homogeneous SIR model:
\begin{equation}\label{3.4}
\left\{
\begin{array}{ll}
(SH)' = - \beta SIH, \\[4pt]
(IH)' =  \beta SIH - \gamma IH,  \\[4pt]
(RH)' =  \gamma IH.
\end{array}
\right.
\end{equation}
The initial conditions of model \cref{3.3} are
\begin{equation}\nonumber
    \begin{array}{ll}
         (Sh)(0) = S_0h_0,\quad (Ih)(0) = I_0h_0, \quad (Rh)(0)=R_0h_0 = 0, \quad  A(0)=N_0(H-h_0).
    \end{array}
\end{equation}
For model \cref{3.4}, there are
\begin{equation}\nonumber
    \begin{array}{ll}
    (SH)(0) = S_0h_0+ N_0(H-h_0),\quad (IH) (0)=I_0h_0,\quad (RH) (0)=R_0h_0=0.
    \end{array}
\end{equation}
We establish the following result that characterizes how spatial heterogeneity in the susceptible population affects the final epidemic size by comparing the homogeneous SIR model with the SIR model with a general moving interface.

\begin{theorem}\label{th:3.2}
    The final size of model \cref{3.3}, denoted by $(Rh)_\infty$, is no greater than that of model \cref{3.4}, denoted by $(RH)_\infty$. That is, $(Rh)_\infty \leq (RH)_\infty$.
\end{theorem}
\begin{proof}
Since the interface equation is given by $h'=I\phi(h)$ with $I(t)\ge 0$, the movement direction of $h(t)$ is governed by the sign of $\phi(h)$. For any given initial condition $h_0$, $h(t)$ cannot switch from expansion to contraction without first reaching a zero of $\phi(h)$, where the interface becomes stationary. Therefore, the expanding interface case $h'(t)\geq 0$ and the contracting interface case $h'(t)\leq 0$ can be treated separately. In what follows, we present the proof for the expanding case, where $h'(t)\geq 0$. In this case, $[h']_+=h'$ and $[h']_-=0$, which implies $(S^v)'\equiv 0$, i.e., $S^v(t)\equiv N_0$. Thus, \cref{3.3} reduces to the following system for the expanding case:
\begin{equation}\label{3.5}
\left\{
\begin{array}{ll}
(Sh)' = N_0h' - \beta SIh, \\[4pt]
(Ih)' =   \beta SIh - \gamma Ih,  \\[4pt]
(Rh)' =   \gamma Ih,      \\[4pt]
A' = -N_0h',   \\[4pt]
h' = I\phi(h).
\end{array}
\right.
\end{equation}
The contracting case, where $h'(t)\leq 0$, can be treated analogously by taking $[h']_+=0$ and $[h']_-=-h'$; the detailed proof is omitted. 

As model \cref{3.4} is a special case of model \cref{3.3} when $h_0=H$, we only need to analyze the monotonicity of $(Rh)_\infty$ with respect to $h_0$.
It follows from model \cref{3.5} that
$$\frac{d(Rh)}{dh} = \frac{\gamma Ih}{I\phi(h)} = \frac{\gamma h}{\phi(h)},\ \text{for}\ 0< h\leq H.$$
Set $U_0=U(0)$ and $U_\infty=\lim_{t\to\infty}U(t)$, where $U$ is a placeholder. A straightforward computation yields $  (Rh) = \int_{h_0}^{h}\frac{\gamma h}{\phi(h)}dh.$
Define an implicit function $\Psi(h_0,h_\infty) = \int_{h_0}^{h_\infty}\frac{\gamma h}{\phi(h)}dh - (Rh)_\infty = 0$, where
$$
        \frac{d\Psi}{dh_\infty} = \frac{\gamma h_\infty}{\phi(h_\infty)} ,~~
         \frac{d\Psi}{dh_0}  = -\frac{\gamma h_0}{\phi(h_0)}.
$$
By the implicit function theorem, it follows that
\begin{equation}\label{3.6}
\frac{dh_\infty}{dh_0} = -\frac{d\Psi/dh_0}{d\Psi/dh_\infty}=\frac{h_0\phi(h_\infty)}{h_\infty\phi(h_0)}>0,~\text{for}~0< h_0,h_\infty\leq H.
\end{equation}

We then consider
$$\frac{d(Sh)}{dh}=\frac{N_0I\phi(h)-\beta SIh}{I\phi(h)} = N_0 - \frac{\beta}{\phi(h)}(Sh).$$
Directly solving the differential equation yields
\begin{equation}\label{3.7}
    (Sh)(h)=e^{-\int_{h_0}^{h}\frac{\beta}{\phi(\eta)}\,d\eta}\left((Sh)_0+N_0\int_{h_0}^{h}e^{\int_{h_0}^{x}\frac{\beta}{\phi(\eta)}\,d\eta}dx\right).
\end{equation}
It follows from the model \cref{3.5} that $(Sh)(t)+(Ih)(t)+(Rh)(t)+A(t)=N_0H$, which means $(Sh)_\infty+(Rh)_\infty+A_\infty =N_0H$ due to $(Ih)_\infty=0$. Define an implicit function
\begin{equation}\label{3.8}
    \Phi(h_0,(Rh)_\infty) = (Sh)_\infty(h_\infty)+(Rh)_\infty+A_\infty(h_\infty) -N_0H =0,
\end{equation}
with $h_\infty=h_\infty(h_0,(Rh)_\infty)$.
By the chain rule, we have
\begin{equation}\nonumber
    \begin{aligned}
      \frac{d(Sh)_\infty(h_\infty)}{dh_0} & = \textstyle\frac{d(Sh)_\infty}{dh_0} + \frac{d(Sh)_\infty}{dh_\infty}\frac{dh_\infty}{dh_0}\\
      &= \textstyle\left(S_0-N_0+\frac{\beta(Sh)_0}{\phi(h_0)}\right)e^{-\int_{h_0}^{h_\infty}\frac{\beta}{\phi(h)}dh} + \frac{N_0h_0\phi(h_\infty)}{h_\infty\phi(h_0)} - \frac{\beta S_\infty h_0}{\phi(h_0)}.\\
    \end{aligned}
\end{equation}
From \cref{3.5}, it is easy to get $A(h) = N_0(H-h)$.
Therefore, it follows from \cref{3.8} that
\begin{equation}\label{3.9}
    \begin{aligned}
        \frac{d(\Phi(h_0,(Rh)_\infty))}{dh_0}& = \textstyle\frac{d(Sh)_\infty(h_\infty)}{dh_0} + \frac{dA_\infty(h_\infty)}{dh_0}   \\
         &= \textstyle\left(S_0-N_0+\frac{\beta(Sh)_0}{\phi(h_0)}\right)e^{-\int_{h_0}^{h_\infty}\frac{\beta}{\phi(h)}dh} - \frac{\beta S_\infty h_0}{\phi(h_0)}.
    \end{aligned}
\end{equation}
From \cref{3.5}, $S'=(N_0-S)h'/h-\beta SI$. Using the chain rule and $h'=I\phi(h)$, we have
$$
\frac{dS}{dh}=\frac{N_0-S}{h}-\frac{\beta S}{\phi(h)}
\ge -\frac{\beta S}{\phi(h)},
$$
where the inequality follows from $S\le N_0$. Gronwall's inequality then gives
$$
S(h)\ge S_0e^{-\int_{h_0}^{h}\frac{\beta}{\phi(\eta)}\,d\eta},
$$
and hence $S_\infty\ge S_0\exp\left(-\int_{h_0}^{h_\infty}\beta/\phi(h)\,dh\right)$. Consequently, it follows from \cref{3.9} that
\begin{equation}\nonumber
    \begin{aligned}
        \frac{d(\Phi(h_0,(Rh)_\infty))}{dh_0}
         &= \textstyle\left(S_0-N_0\right)e^{-\int_{h_0}^{h_\infty}\frac{\beta}{\phi(h)}dh} + \frac{\beta h_0}{\phi(h_0)}\left(S_0 e^{-\int_{h_0}^{h_\infty}\frac{\beta}{\phi(h)}dh}-S_\infty\right)<0.
    \end{aligned}
\end{equation}

From \cref{3.8}, we notice that
$$
    \frac{d(\Phi(h_0,(Rh)_\infty))}{d(Rh))_\infty}  = 1-\frac{\beta S_\infty}{\gamma}>0,
$$
as the effective reproduction number in the epidemic region is $R_e(t) = \beta S_\infty/\gamma<1$, when $t\to\infty$.
By the implicit function theorem, we have
$$\frac{d(Rh)_\infty}{dh_0} = -\frac{d\Phi/dh_0}{d\Phi/d(Rh)_\infty} >0,~\text{for}~0< h_0,h_\infty\leq H.$$
Therefore, $(Rh)_\infty$ is increasing with respect to $h_0$.
Since $(RH)_\infty =(Rh)_\infty|_{h_0=H}$ and $h_0\leq H$ in \cref{3.5}, we have
$$(Rh)_\infty \leq (RH)_\infty.$$
This completes the proof.
\end{proof}

\subsection{Herd immunity}

Herd immunity refers to the phenomenon whereby a sufficiently high proportion of the population acquires immunity (through infection or vaccination), leading to a decline in the number of infectious individuals. The herd immunity threshold (HIT) is defined as the minimum proportion of immune individuals required to prevent sustained disease transmission. Therefore, determining the HIT is equivalent to identifying the proportion of immune individuals at the peak of the infectious population. We now state the following result.

\begin{theorem}\label{th:3.3}
  The herd immunity threshold of model \cref{3.3}, denoted by $HIT^f$, is no greater than that of model \cref{3.4}, denoted by $HIT^s$; that is, $HIT^f \leq HIT^s$.
\end{theorem}

\begin{proof}
As discussed in the proof of \cref{th:3.2}, the moving interface cannot switch between expansion and contraction for any given initial condition $h_0$. Hence the expansion and contraction cases may be considered separately. We prove the result for the expanding case $h'(t)\ge 0$, under which system \cref{3.3} reduces to \cref{3.5}. The contracting case follows by the same argument and is omitted.

In model \cref{3.4}, the number of susceptible people at the moment $t_1^*$ when infections peak is $(SH)(t_1^*) = \gamma H/\beta$ by letting $(IH)'|_{t_1^*} = 0$. Furthermore, the proportion of immune individuals at $t_1^*$ is 
$$\frac{1-(SH)(t_1^*)}{N_0H} = 1-\frac{\gamma}{N_0\beta},$$ 
which is the herd immunity threshold of the classical SIR model denoted by $HIT^s$.

Similarly, in model \cref{3.5}, $(Sh)(t_2^*) = \gamma h/\beta$ with $t_2^*$ being the peak time. Thereby, we have the following inequality
\begin{equation}\nonumber
\begin{array}{l}
    HIT^f 
    = 1-\frac{(Sh)(t_2^*)+N_0(H-h(t_2^*))}{N_0H}
    = \frac{h(t_2^*)}{H}\left(1-\frac{\gamma}{\beta N_0}\right)\leq HIT^s, 
\end{array}
\end{equation}
because $h(t)\leq H$. Moreover, we can give the implicit expression satisfied by $h(t_2^*)$. It follows from \cref{3.7} that $h(t^*_2)$ satisfies the following relationship
\begin{equation}\label{3.10}
    \begin{aligned}
       & (Sh)(t_2^*) = \textstyle\frac{\gamma}{\beta}h(t_2^*)= e^{-\int_{h_0}^{h(t_2^*)}\tfrac{\beta}{\phi(h)}dh}\left((Sh)_0 + N_0\int_{h_0}^{h(t_2^*)}e^{\int_{h_0}^x\tfrac{\beta}{\phi(h)}dh}dx\right).\\
    \end{aligned}
\end{equation}
This completes the proof.
\end{proof}

In conclusion, focusing on the transmission process during one epidemic wave, we quantified the impact of spatio-temporal heterogeneity on the epidemics in terms of the final size and the herd immunity threshold. Moreover, the main conclusion that the spatio-temporal heterogeneity of susceptible can reduce the final size and the herd immunity threshold is in line with the simulation results in our previous study \cite{Tang2024ManagingSH}.  To further investigate the impact of the heterogeneity on the disease transmission over the long term, we extend model \cref{3.1} by incorporating demographic dynamics and examines its dynamic behaviors in the following section.

\section{Model with demographic dynamic}

Based on model \cref{3.1}, the SIR model with a general moving interface incorporating the demographic dynamic is given by
\begin{equation}\label{4.1}
\left\{
\begin{array}{ll}
S' = \frac{S^v-S}{h}[h']_+ - \beta SI + \Lambda_1 - \mu S, & x\in (0,h(t)), \\[4pt]
I' =  -\frac{I}{h}h' + \beta SI - \gamma I - \mu I, & x\in (0,h(t)), \\[4pt]
R' =  -\frac{R}{h}h' + \gamma I - \mu R,      & x\in (0,h(t)), \\[4pt]
(S^v)' = \frac{S-S^v}{H-h}[h']_- + \Lambda_2 - \mu S^v,    &x \in (h(t),H),  \\[4pt]
h' = I\phi(h).
\end{array}
\right.
\end{equation}
Here, $\Lambda_1$ and $\Lambda_2$ denote the birth rates per unit length in $(0,h)$ and $(h,H)$, respectively, with $\Lambda_1\leq \Lambda_2$. $\mu$ denotes the natural mortality rate per unit length. Since $S, I, S^v, h$ are decoupled from $R$, we only consider the following simplified system
\begin{equation}\label{4.2}
\left\{
\begin{array}{ll}
S' = \frac{S^v-S}{h}[h']_+ - \beta SI + \Lambda_1 - \mu S, & x\in (0,h(t)), \\[4pt]
I' =  -\frac{I}{h}h' + \beta SI - \gamma I - \mu I, & x\in (0,h(t)), \\[4pt]
(S^v)' = \frac{S-S^v}{H-h}[h']_- + \Lambda_2 - \mu S^v,    &x \in (h(t),H),  \\[4pt]
h' = I\phi(h).
\end{array}
\right.
\end{equation}
The positive invariant set of model \cref{4.2} is
$$\Omega_2=\left\{(S,I,S^v,h)\in\mathbb{R}^4_+ \;\middle|\; S\leq S^v\leq \frac{\Lambda_2}{\mu},\ 0< h\leq H \right\}.$$

\subsection{Existence and stability of equilibria}

It is easy to obtain that model \cref{4.2} always has a disease-free equilibrium $E^0=(S^0,I^0,(S^v)^0,h^0)=(\frac{\Lambda_1}{\mu},0,\frac{\Lambda_2}{\mu},h^0)$. Here, $h^0$ can be any value in $(0,H]$, because $h'(t)\equiv0$ when $I^0=0$. Therefore, the disease-free equilibria form a one-parameter family
$$\mathcal{E}^0=\left\{E^0(h^0)=\left(\frac{\Lambda_1}{\mu}, 0, \frac{\Lambda_2}{\mu},h^0\right): h^0\in(0,H]\right\}.$$
The endemic equilibria $E^*=(S^*,I^*,(S^v)^*,h^*)$ satisfy
\begin{equation}\label{4.3}
S^*=\frac{\gamma+\mu}{\beta},\ \ \  I^*=\frac{\Lambda_1}{\gamma+\mu}-\frac{\mu}{\beta},\ \ \   (S^v)^*=\frac{\Lambda_2}{\mu},\ \ \  \phi(h^*)=0
\end{equation}
with $0<h^*\leq H$. The basic reproduction number of model \cref{4.2} can be defined as follows:
\begin{equation}\label{4.4}
	R_0=\frac{\Lambda_1\beta}{\mu(\mu+\gamma)}.
\end{equation}
Next, we have the following conclusion.

\begin{theorem}\label{th:4.1}
If $R_0<1$, then model \cref{4.2} admits no endemic equilibrium. In this case, each disease-free equilibrium $E^0(h^0)\in\mathcal{E}^0$ is locally stable but not asymptotically stable, and every solution with nonnegative initial condition converges to one equilibrium $E^0(h^\infty)\in\mathcal{E}^0$ as $t\to\infty$, where $h^\infty$ is uniquely determined by the initial value and parameters. If $R_0>1$, then any disease-free equilibrium in $\mathcal{E}^0$ is unstable.
\end{theorem}
\begin{proof} 
    To ensure the existence of the endemic equilibrium, there should be $I^*=\frac{\Lambda_1}{\gamma+\mu}-\frac{\mu}{\beta}>0$, which is equivalent to $R_0>1$. Therefore, there is no endemic equilibrium when $R_0<1$.

    At a fixed disease-free equilibrium $E^0(h^0)\in\mathcal{E}_0$, the expanding and contracting interface formulations of \cref{4.2} have different linearization matrices because the cross-interface transfer terms are represented differently. However, these matrices yield the same characteristic equation:
    $$\lambda(\lambda+\mu)^2\left(\lambda-\left(\frac{\beta\Lambda_1}{\mu}-\gamma-\mu\right)\right)=0.$$
    When $R_0<1$, this equation has one zero eigenvalue and three eigenvalues with negative real parts. The zero eigenvalue corresponds to variations in the position of the moving interface $h^0$ along the continuum of disease-free equilibria. Therefore, the center dynamics are neutral with reduced equation $m'=0$, while all transverse directions are exponentially attracting. Hence each disease-free equilibrium $E^0(h^0)$ is locally stable, but not asymptotically stable.

    When $R_0>1$, there is a positive eigenvalue $\lambda_+=\frac{\beta\Lambda_1}{\mu}-\gamma-  \mu$, which implies that $E^0$ is unstable. As a result, the local stability of each disease-free equilibrium in $\mathcal E^0$ for $R_0<1$, as well as its instability for $R_0>1$, has been established by the linearization and center-manifold analysis above. It remains to prove the global convergence when $R_0<1$. For the global convergence proof, the expanding and contracting cases lead to different density-redistribution terms, but the estimates are analogous. Hence, we only present the expanding case below, where $[h']_+=h'$ and $[h']_-=0$ in \cref{4.2}.

    Since $(S^v)'=\Lambda_2-\mu S^v$,
    we have
    \begin{equation}\label{4.5}
        S^v(t)=\frac{\Lambda_2}{\mu}+\left(S^v(0)-\frac{\Lambda_2}{\mu}\right)e^{-\mu t},
    \end{equation}
    and hence $\lim_{t\to\infty}S^v(t)=\frac{\Lambda_2}{\mu}$.
    It follows from $0<h(t)\leq H$ and $h'=I\phi(h)$ that $h$ is bounded and monotone in $t$ until it reaches an equilibrium point. Therefore, the limit
    $$h^\infty:=\lim_{t\to\infty}h(t)\in (0,H]$$
    exists. For any $0<\epsilon_1<h_\infty$, there is $T_1(\epsilon_1)>0$ such that $|h(t)-h^\infty|<\epsilon_1$ for $t>T_1$. Since $h(t)$ is monotone and converges to $h^\infty$, we have
    \begin{equation}\label{4.6}
    \int_{t}^\infty |h'(s)|ds=|h^\infty-h(t)|<\infty,~\text{for}~ t\geq0.
    \end{equation}
    Let $M_v:=\max\left\{S^v(0),\frac{\Lambda_2}{\mu}\right\}$. Then $S^v(t)\le M_v$ for all $t\ge0$. From \cref{4.2}, for $t\ge T_1$, we obtain
    $$ S' 
    \leq \frac{S^v}{h}\left|h'\right|+\Lambda_1-\mu S 
    \leq \frac{M_v}{h^\infty-\epsilon_1}\left|h'\right|+\Lambda_1-\mu S.$$
    By the method of constant variation, when $t>T_1$,
    $$\textstyle S(t)\leq S(T_1)e^{-\mu (t-T_1)}+\frac{\Lambda_1}{\mu}\left(1-e^{-\mu (t-T_1)}\right)
      +\frac{M_v}{h^\infty-\epsilon_1}\int_{T_1}^t e^{-\mu(t-s)}|h'(s)|ds.$$
    Since $|h'|\in L^1(T_1,\infty)$ by \cref{4.6}, there is
    $$\limsup_{t\to\infty}S(t)\le \frac{\Lambda_1}{\mu}.$$

    From \cref{4.2}, we have $(Ih)'=(\beta S - (\gamma+\mu)) (Ih)$. Since $R_0<1$, we can choose $\epsilon_2>0$ such that $\beta\left(\frac{\Lambda_1}{\mu}+\epsilon_2\right)-(\gamma+\mu)<0$. Together with $\limsup_{t\to\infty}S(t)\le\Lambda_1/\mu$, this implies that there exists $T_2>T_1$ such that for $t\geq T_2$,
    $$S(t)\leq \Lambda_1/\mu+\epsilon_2, \qquad (Ih)'\leq \left(\beta\left(\frac{\Lambda_1}{\mu}+\epsilon_2\right)-(\gamma+\mu)\right)(Ih).$$
    Hence, $(Ih)(t)\to0 ~\text{as}~t\to\infty$. Since $h^\infty\in(0,H]$, we conclude that
    $$\lim_{t\to\infty}I(t)=0.$$
     
    Next, for any $\epsilon_3>0$, there exists $T_3>T_2$ such that for all $t\geq T_3$, $I(t)<\epsilon_3$ and $S(t)<\Lambda_1/\mu+\epsilon_2$. Together with $S^v(t)\leq M_v$, we have
    $$ S' \geq -\frac{M_v+\Lambda_1/\mu+\epsilon_2}{h^\infty-\epsilon_1}\left|h'\right|-\beta \epsilon_3 S+\Lambda_1-\mu S.$$
    Again using the method of constant variation and \cref{4.6}, we obtain
    $
     \liminf_{t\to\infty}S(t)\geq\frac{\Lambda_1}{\mu+\beta\epsilon_3}.
    $
    Letting $\epsilon_3\to0^+$, we get $\liminf_{t\to\infty}S(t)\geq \frac{\Lambda_1}{\mu}$. Combining this with the previous upper bound yields
    $$\lim_{t\to\infty}S(t)=\frac{\Lambda_1}{\mu}.$$
    This completes the proof.
\end{proof}

\begin{remark}\label{re:4.2}
Although $h^\infty$ is in general not explicitly available, the qualitative behavior of $h(t)$ can still be understood from the sign structure of $\phi(h)$ and the initial value $h(0)$. In particular, one can determine whether $h(t)$ is increasing or decreasing, and thereby locate the interval in which $h^\infty$ lies. For Case 1 and 2 in \cref{tab:1}, $\phi(h)$ remains nonnegative in the relevant range, so that $h(t)$ is increasing for any initial value $h(0)$. Consequently, $h(0)\leq h(t)\le H$, and hence $h^\infty$ lies in $[h(0),H]$.
For Case 3 in \cref{tab:1}, the behavior depends on the location of $h(0)$. If $h(0)\in(0,h_1)$ or $(h_2,H)$, then $h(t)$ is increasing, so $h^\infty$ belongs to $(h(0),h_1]$ or $(h(0),H]$, respectively. If $h(0)\in(h_1,h_2)$, then $h(t)$ is decreasing, and thus $h^\infty\in[h_1,h(0))$.
\end{remark}


\cref{th:4.1} implies that the disease eventually disappears when $R_0<1$, which is consistent with the classical SIR model. Next, we consider the existence and stability of endemic equilibria.

\begin{theorem}\label{th:4.3}
    When $R_0>1$, system \cref{4.2} has at most three endemic equilibria $E^*_i=(S^*,I^*,(S^v)^*,h^*_i),~i=1,2,3$. 
   In particular, 
    
    \vspace{0.2cm}
    \noindent $(\mathrm{i})$ if $\phi(\frac{H}{2})<0$, there are three endemic equilibria $E^*_i,~i=1,2,3$, with $h^*_1=h_1<h^*_2=h_2<h^*_3=H$. Moreover, $E^*_1$ and $E^*_3$ are bistable, while $E^*_2$ is unstable;
    
    \noindent $(\mathrm{ii})$ if $\phi(\frac{H}{2})>0$, there is a unique endemic equilibrium $E^*_3$ with $h^*_3=H$, which is global asymptotically stable.
\end{theorem}
\begin{proof}

Although the expanding and contracting interface formulations of \cref{4.2} lead to different linearization matrices at the endemic equilibrium $E_i^*$, the resulting characteristic equation in both cases is the same:
\begin{equation}\label{4.7}
    \begin{array}{ll}
         (\lambda-I^*\phi'(h^*_i))(\lambda+\mu)\left(\lambda^2+\frac{\beta\Lambda_1}{\mu+\gamma}\lambda+\beta\Lambda_1-\mu(\mu+\gamma)\right)=0.
    \end{array}
\end{equation}
Thus, the four eigenvalues satisfy
$$
\lambda_1=I^*\phi'(h_i^*), \quad \lambda_2=-\mu,  \quad \lambda_3\lambda_4=\beta\Lambda_1-\mu(\mu+\gamma),  \quad \lambda_3+\lambda_4=-\frac{\beta\Lambda_1}{\mu+\gamma},
$$
and $\Delta=\left(\frac{\beta\Lambda_1}{\mu+\gamma}\right)^2-4(\beta\Lambda_1-\mu(\mu+\gamma))$. When $R_0>1$, it directly follows from \cref{tab:1} that $(\mathrm{i})$ holds and $E^*_3$ is locally asymptotically stable when $\phi(\frac{H}{2})>0$.

Next, we prove the global asymptotic stability of $E^*_3$ when $\phi(\frac{H}{2})>0$. In this case, we have $ \phi(h)\geq0$ for $h\in(0,H]$ which implies $h'(t)\geq 0$ for $t\geq0$. This corresponds to the expanding interface case where $\lim_{t\to\infty}(S^v)(t)=\Lambda_2/\mu=(S^v)^*$ by \cref{4.5}. Therefore, system \cref{4.2} can be written as the following asymptotically autonomous system
\begin{equation}\label{4.8}
\left\{
\begin{array}{ll}
S' = \frac{S^v(t)-S}{h}h' - \beta SI + \Lambda_1 - \mu S, & x\in (0,h(t)), \\[4pt]
I' =  -\frac{I}{h}h' + \beta SI - \gamma I - \mu I, & x\in     (0,h(t)), \\[4pt]
h' = I\phi(h).
\end{array}
\right.
\end{equation}
with the autonomous limit system
\begin{equation}\label{4.9}
\left\{
\begin{array}{ll}
\tilde{S}' = \frac{(S^v)^*-\tilde{S}}{\tilde{h}}\tilde{h}' - \beta \tilde{S}\tilde{I} + \Lambda_1 - \mu \tilde{S}, & x\in (0,\tilde{h}(t)), \\[4pt]
\tilde{I}' =  -\frac{\tilde{I}}{\tilde{h}}\tilde{h}' + \beta \tilde{S}\tilde{I} - \gamma \tilde{I} - \mu \tilde{I}, & x\in     (0,\tilde{h}(t)), \\[4pt]
\tilde{h}' = \tilde{I}\phi(\tilde{h}).
\end{array}
\right.
\end{equation}
The unique endemic equilibrium of \cref{4.9} is $\tilde{E}^*=(S^*,I^*,H)$. For the limit system, we consider the Lyapunov function
$$V(\tilde{S},\tilde{I},\tilde{h})=\tilde{S}-S^*-S^*\ln\tfrac{\tilde{S}}{S^*}+\tilde{I}-I^*-I^*\ln\tfrac{\tilde{I}}{I^*}+C\ln\tfrac{H}{\tilde{h}},~C>(\sqrt{(S^v)^*}-\sqrt{S^*})^2+I^*.$$
Along \cref{4.9}, direct calculation gives 
\begin{equation}\nonumber
\begin{aligned}
 V' &= -\tfrac{\beta\Lambda_1}{(\gamma+\mu)\tilde{S}}(\tilde{S}-S^*)^2 +\tfrac{\tilde{I}\phi(\tilde{h})}{\tilde{h}}\left(\tfrac{1}{\tilde{S}}((S^v)^*-\tilde{S})(\tilde{S}-S^*)+I^*-\tilde{I}-C\right) \\
&\leq -\tfrac{\beta\Lambda_1}{(\gamma+\mu)\tilde{S}}(\tilde{S}-S^*)^2+\tfrac{\tilde{I}\phi(\tilde{h})}{\tilde{h}}((\sqrt{(S^v)^*}-\sqrt{S^*})^2+I^*-C)\leq0.
\end{aligned}
\end{equation}
Moreover, the largest invariant subset of $\{ V'=0\}$ is $\{\tilde{E}^*\}$. By LaSalle's invariance principle, $\tilde{E}^*$ is globally asymptotically stable for the limit system \cref{4.9}. Therefore, the basin of attraction of $\tilde{E}^*$ in the limit system is $$W^s(\tilde{E}^*)=\{(S,I,h):S>0,~I>0,~0<h\leq H\}.$$

Since $h'(t)\ge0$ and $h(t)\le H$, we have $h'\in L^1(0,\infty)$ by \cref{4.6}. Moreover,
$$
(S+I)'\le \frac{M_v}{h(0)}h' + \Lambda_1-\mu(S+I).
$$
The method of constant variation then implies that $S(t)+I(t)$ is ultimately bounded. Together with $h(t)\in[h(0),H]$ and $0\leq S^v(t)\leq M_v$, every positive forward orbit of \cref{4.8} is precompact.
We claim that $\omega(x_0)\cap W^s(\tilde{E}^*)\neq\varnothing$ for every positive initial condition $x_0$. By contradiction, suppose that $\omega(x_0)\cap W^s(\tilde{E}^*)=\varnothing$, which implies $\lim_{t\to\infty}I(t)=0$. Since $\phi(h)$ is bounded on $[h(0),H]$, we have $h'(t)=I(t)\phi(h)\to0$ and then $S'(t)=\Lambda_1-\mu S+o(1)$. Thus, $\lim_{t\to\infty}S(t)=S^0=\Lambda_1/\mu$. For any small $\varepsilon>0$, there exists $T>0$ such that $\frac{\Lambda_1}{\mu}-\varepsilon\leq S(t)\leq\frac{\Lambda_1}{\mu}+\varepsilon,~ 0\leq h'(t)\leq \frac{h(0)\beta\varepsilon}{2}$ for $t>T$. Since $R_0>1$, by choosing $\varepsilon>0$ sufficiently small, we have $\frac{\beta\Lambda_1}{\mu}-(\gamma+\mu)\geq 2\beta\varepsilon$. From system \cref{4.2}, there is
$$I'(t)\geq I(t)\left(-\frac{h'(t)}{h(0)}+\beta(\frac{\Lambda_1}{\mu}-\varepsilon)-(\gamma+\mu)\right) \geq \frac{1}{2}\beta\varepsilon I(t)>0,~\forall~ t>T.$$
This conflicts with $\lim_{t\to\infty}I(t)=0$, implying that the $\omega(x_0)\cap W^s(\tilde{E}^*)\neq\varnothing$. Finally, by the Theorem 2.3 in \cite{Thieme1994}, we obtain that $\lim_{t\to\infty}(S(t),I(t),h(t))=\tilde{E}^*$. Combining with $\lim_{t\to\infty}S^v(t)=(S^v)^*$, the equilibrium $E^*_3$ of system \cref{4.2} is globally attracting. 

Together with the local asymptotic stability, we can prove that when $\phi(\frac{H}{2})>0$, the unique endemic equilibrium $E^*_3$ of system \cref{4.2} is globally asymptotically stable. This completes the proof.
\end{proof}

\begin{theorem}\label{th:4.4}  
    There exists $\mu_{lc}$ such that $\phi(H/2;\mu_{lc})=0$, and system \cref{4.2} undergoes a saddle-node bifurcation at $\mu_l=\mu_{lc}$.
\end{theorem}
\begin{proof}
It follows from \cref{2.6} that $\phi(H/2;\mu_l)$ is continuous and strictly decreasing with respect to $\mu_l$. By Cases 2 and 3 in Table 1, there exist $\mu_l^1<\mu_l^2$ such that $\phi(H/2;\mu_l^1)>0$ and $\phi(H/2;\mu_l^2)<0$. By the intermediate value theorem, there exists $\mu_{lc}\in(\mu_l^1,\mu_l^2)$ such that $\phi(H/2;\mu_{lc})=0$. Set $h_c^*=H/2$, and let $E_c^*$ be the corresponding endemic equilibrium. At $\mu_l=\mu_{lc}$, the symmetry of $\phi$ about $H/2$ and \cref{tab:1} give $\phi(h_c^*;\mu_{lc})=\phi_h(h_c^*;\mu_{lc})=0$ and $\phi_{hh}(h_c^*;\mu_{lc})\neq0$. Hence the characteristic equation \cref{4.7} has a simple zero eigenvalue in the $h$-direction, and all other eigenvalues have negative real parts.

Although $[h']_+$ and $[h']_-$ are not differentiable at $h'=0$, we have $h'=I\phi(h;\mu_{lc})=\frac12I^*\phi_{hh}(h_c^*;\mu_{lc})(h-h_c^*)^2+O(|h-h_c^*|^3)$. Since $\phi_{hh}(h_c^*;\mu_{lc})\neq0$, the sign of $h'$ is fixed for $0<|h-h_c^*|\ll1$. Thus the vector field locally agrees with one smooth branch, so the center-manifold reduction is applicable. Writing $\zeta=h-h_c^*$ and $\nu=\mu_l-\mu_{lc}$, the reduced equation is
$$
        \zeta'=I^*\phi_{\mu_l}(h_c^*;\mu_{lc})\nu
        +\frac12 I^*\phi_{hh}(h_c^*;\mu_{lc})\zeta^2
        +O(|\zeta|^3+|\nu \zeta|+\nu^2).
$$
The strict monotonicity of $\phi(H/2;\mu_l)$ in $\mu_l$ gives $\phi_{\mu_l}(h_c^*;\mu_{lc})\neq0$. Together with $I^*>0$ and $\phi_{hh}(h_c^*;\mu_{lc})\neq0$, this verifies the saddle-node nondegeneracy conditions. This completes the proof.
\end{proof}

\begin{figure}[htbp]
	\centering
	\includegraphics[width=0.8\textwidth]{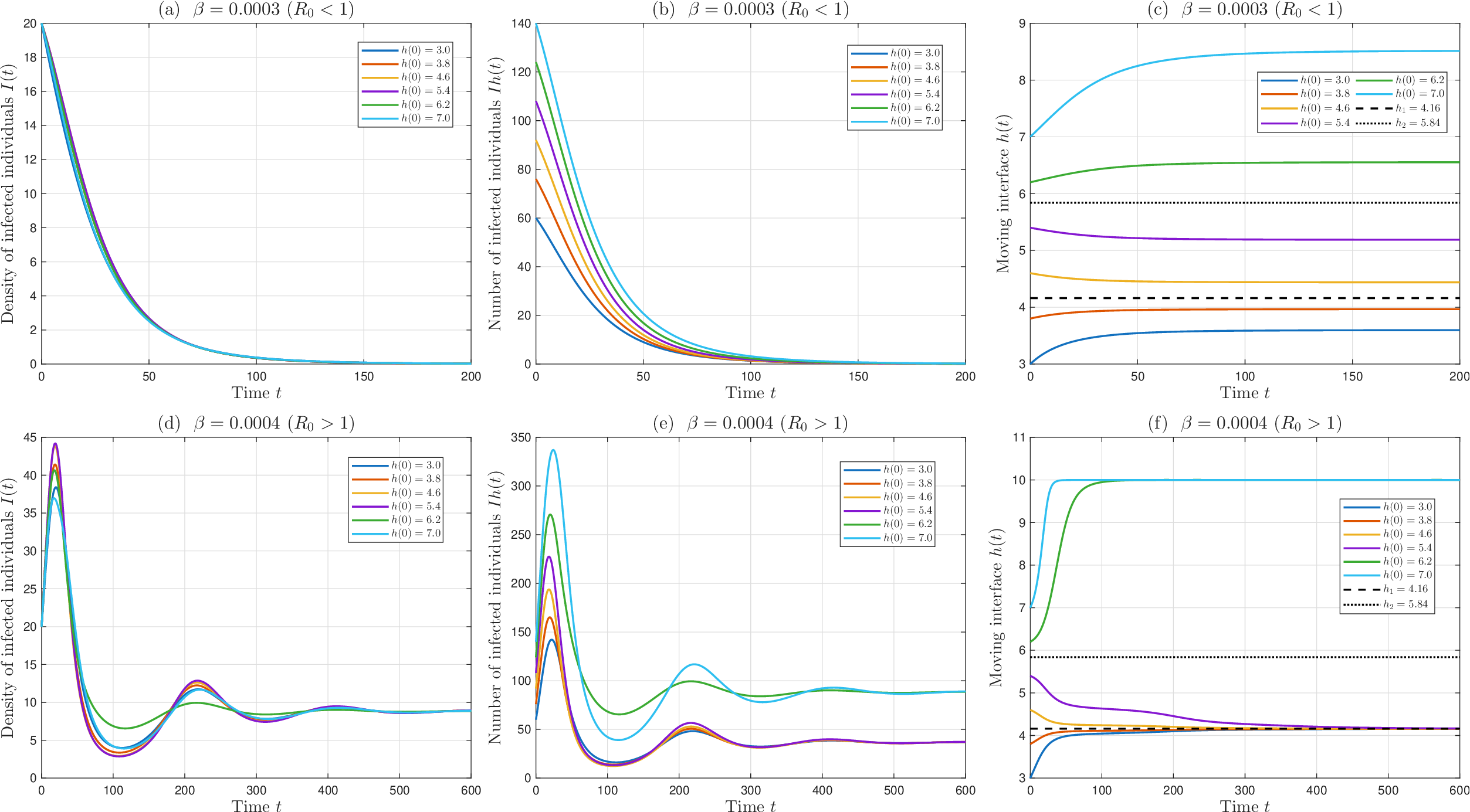}
	\caption{Impact of the initial condition $h(0)$ on infection dynamics and the moving interface in the presence of demographic processes. Panels $\mathrm{(a)-(c)}$ illustrate the case of $R_0<1$ with $\beta=0.0003$. Panels $\mathrm{(d)-(f)}$ illustrate the case of $R_0>1$ with $\beta=0.0004$. The initial value of the moving interface $h(0)$ varies from $3.0$ to $7.0$ with step $0.8$. The other initial conditions are $S_0=980,\ I_0=20,\ R_0=0,\ S^v(0)=1000$. The other parameters are $\gamma=0.3,\ \Lambda_1=14,\ \Lambda_2=14.29,\ \mu=0.01429,\ \mu_s=0.05,\ \mu_l=0.055,\ R_s=2,\ R_l=H=10$.}
	\label{fig:2}
\end{figure}

Based on the above theorems, we present several numerical examples to illustrate the evolution patterns of the moving interface and the influence of spatio-temporal heterogeneity on disease transmission.
In the numerical examples, we choose an exponential form of the short-range kernel and the long-range kernel as follows
$$J_s(x) = \textstyle\frac{1}{2R_s}e^{\tfrac{-|x|}{R_s}},\  J_l(x) = \frac{1}{2R_l}e^{\tfrac{-|x|}{R_l}}~\text{where}~R_s<R_l.$$
Then from \cref{2.6}, we have
$$\phi(h) = -\textstyle\frac{\mu_sR_s}{2}(e^{\frac{h-H}{R_s}} - 1 - e^{\frac{-H}{R_s}} + e^{\frac{-h}{R_s}}) + \frac{\mu_lR_l}{2}(e^{\frac{h-H}{R_l}} - 1 - e^{\frac{-H}{R_l}} + e^{\frac{-h}{R_l}}).$$
As shown in \cref{fig:2}(a)--(b), when the basic reproduction number is less than one, the infectious population always becomes extinct, regardless of the initial interface position. However, the limiting interface, and hence the affected region, depends strongly on $h(0)$. In \cref{fig:2}(c), the interface may stabilize either at a high level between $h_2$ and $H$ or at an intermediate level below $h_2$, indicating that the effective susceptible population does not necessarily coincide with the whole population in the long run. This is analogous to the single-wave case without demographic dynamics. A similar phenomenon occurs when $R_0>1$: although the infectious density converges to the same endemic equilibrium for different initial interface positions, the interface may stabilize either at $H$ or at an intermediate value $h_1$. Consequently, the total infectious population can approach different limiting levels, depending on the asymptotic interface position, as illustrated in \cref{fig:2}(e).

\begin{figure}[htbp]
    \centering
    \includegraphics[width=0.8\textwidth]{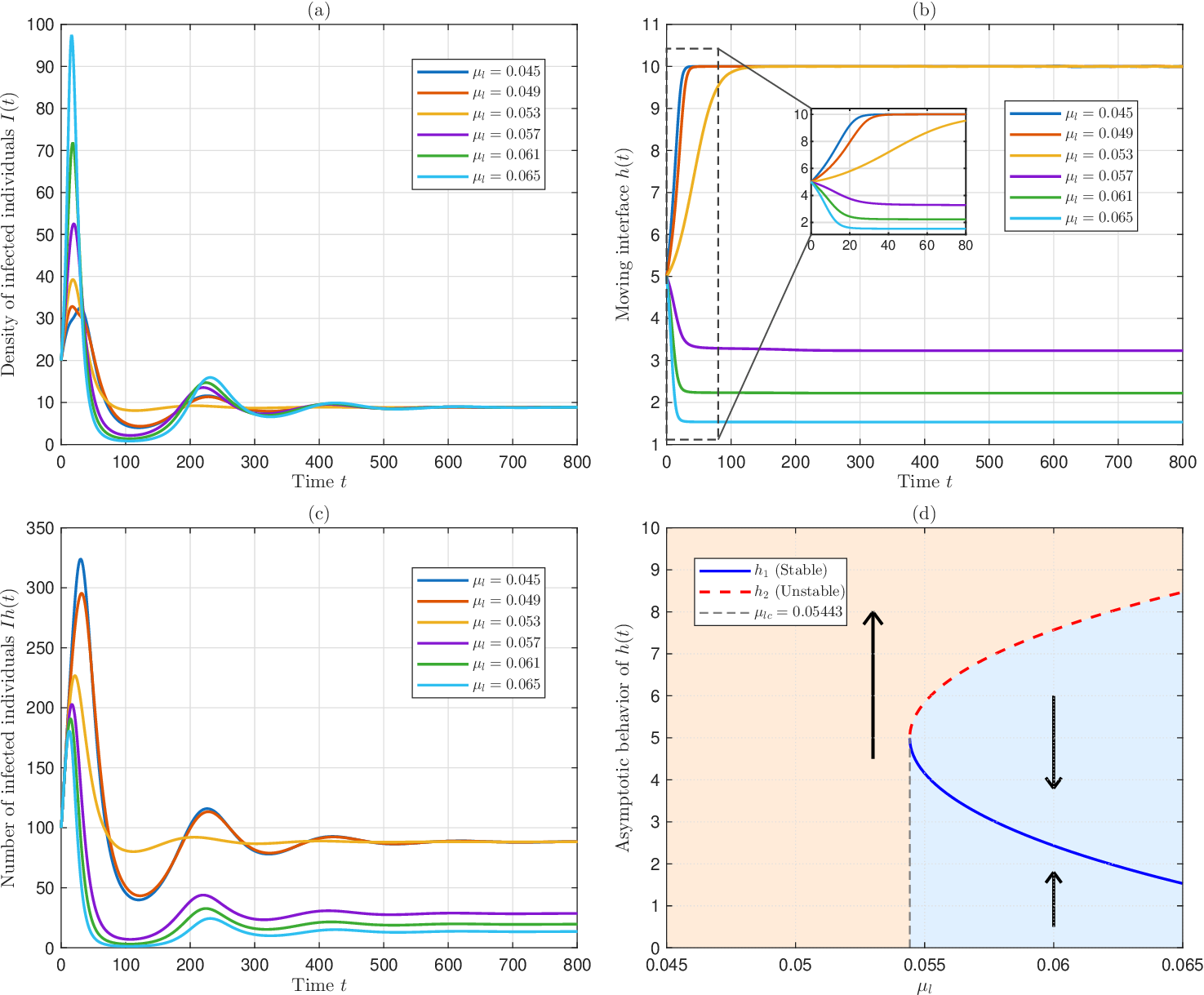}
    \caption{Impact of the parameter $\mu_l$ on infection dynamics and the moving interface in the presence of demographic processes. $\mathrm{(a)}$-$\mathrm{(c)}$ Profile of the density of infected individuals, the moving interface $h(t)$, and the number of infected population, respectively.  $\mathrm{(d)}$ Saddle-node bifurcation of the equilibria with respect to $\mu_l$ with $\mu_l$ varies from $0.045$ to $0.065$. The initial value of the moving interface is fixed as $h(0)=5$. The rest initial conditions and parameter values are fixed as the same as those in \cref{fig:2}.}
    \label{fig:3}\vspace{-0.3cm}
\end{figure}

In \cref{fig:3}, we further illustrate how the parameter \(\mu_l\), which measures the sensitivity of the moving interface to long-range infectious pressure, shapes the transmission dynamics. As shown in \cref{fig:3}(a)--(b), for the same initial condition, increasing $\mu_l$ can cause the moving interface to shift from the maximal spatial extent $H$ to an intermediate value. Correspondingly, although the infectious density at the endemic equilibrium remains unchanged, the total infectious population decreases from a high level to a low level as the limiting moving interface shrinks. This transition is consistent with the saddle-node bifurcation of equilibria proved in \cref{th:4.3}, as illustrated in \cref{fig:3}(d).

\section{Conclusion and discussion} 

Spatio-temporal heterogeneity is an important feature of infectious disease transmission and should be accounted for in epidemic modeling whenever possible. However, models that explicitly incorporate such heterogeneity, including partial differential equations and free-boundary partial differential equations, are typically high-dimensional and strongly nonlinear, which substantially complicates both analysis and parameter estimation from data. This suggests the value of an intermediate framework that preserves the simplicity and tractability of classical homogeneous compartment models while incorporating key heterogeneous effects, so that one may retain the advantages of compartment-based modeling and at the same time improve model realism and predictive accuracy. While some of our recent works have moved in this direction by embedding the spatio-temporal heterogeneity of susceptible populations into SIR-type models, a general framework for such constructions is still unavailable. The concept of moving-interface ordinary differential equations is proposed here as one step toward such a framework.

Based on the proposed concept of moving-interface ODEs, we develop a general framework of moving-interface compartment models for infectious disease transmission by assuming that the infectious compartments drives the evolution of the interface. The generality of the framework lies in two aspects: it is formulated on the basis of a broad class of infectious disease compartment models, and it is flexible enough to recover the free-boundary forms commonly used in partial differential equation models with free boundary. Since compartmental modeling in epidemiology has produced a large and diverse collection of model structures, this general framework can be adapted to many specific settings, and hence can generate a broad range of concrete models for studying practical transmission problems. To assess the effectiveness of the proposed framework, we particularize it to a moving-interface SIR model, while keeping the moving interface in the general form.

In the absence of demographic dynamics, we proved that both the final epidemic size and herd immunity threshold in the moving-interface SIR model are smaller than those in the classical  SIR compartment model. This result provides theoretical evidence that the spatio-temporal heterogeneity of susceptible individuals may reduce both the final epidemic size and the herd immunity threshold. For a particular form of the interface evolution equation, the model recovers a specific model studied in our previous work \cite{Tang2024ManagingSH}, in which the same conclusion was verified numerically. In addition, fitting the model to epidemic data shows that this specific model under the proposed general framework provides a better prediction of the COVID-19 epidemic curve and improves the prediction accuracy of the final epidemic size by 18.6\%. 

When demographic dynamics are incorporated, the basic reproduction number still acts as the threshold quantity governing the stability of the disease-free equilibrium of the moving-interface SIR model: the disease-free equilibrium is stable when $R_0<1$ and unstable when $R_0>1$. For $R_0>1$, two qualitatively different cases may occur. In one case, there exists a unique endemic equilibrium, which is globally asymptotically stable. In the other case, three positive equilibria coexist, with bistability arising between two of them. As the parameter $\mu_l$ varies, these positive equilibria undergo a saddle-node bifurcation. This bistable structure indicates that the long-time behavior of the interface depends not only on the parameters associated with interface movement, but also on the initial interface position, which is consistent with observations in free-boundary PDE models \cite{Kim2013AnSE}. From a biological perspective, this result suggests that long-range movement infectious pressure may promote epidemic containment when it is effectively detected and controlled. In addition, under certain conditions, the moving interface cannot expand beyond a critical threshold. As a consequence, even for an endemic disease, not all biologically susceptible individuals eventually become effectively susceptible.

In conclusion, we proposed a general framework of moving-interface ODEs for infectious disease transmission. When specialized to the SIR case with a general moving interface, the framework yields useful mechanistic insight into the role of spatio-temporal heterogeneity in disease transmission, and also demonstrates potential for data fitting and improved predictive accuracy. Since infectious disease compartment models have been developed into a broad range of structures and are known to generate rich dynamical behaviors, the proposed framework can be extended in multiple directions to produce a family of related models. This may open the way to the study of a broader class of dynamical phenomena under heterogeneous transmission mechanisms. 
At the same time, the present study only focuses on a bounded region in order to describe both expansion and contraction of the epidemic region, although purely expanding interfaces may be extended to unbounded domains. Moreover, the current framework does not yet account for feedback from interface dynamics to transmission-related quantities, such as the transmission rate. These issues constitute natural and important directions for future work.


\bibliographystyle{siamplain}
\bibliography{references}

\end{document}